\documentclass[journal]{IEEEtran}
\usepackage{amsmath,amsfonts}
\usepackage{algorithmic}
\usepackage{algorithm}
\usepackage{array}
\usepackage[caption=false,font=normalsize,labelfont=sf,textfont=sf]{subfig}
\usepackage{textcomp}
\usepackage{stfloats}
\usepackage{url}
\usepackage{verbatim}
\usepackage{graphicx}
\usepackage{cite}
\usepackage{booktabs,multirow}
\usepackage{xcolor}
\usepackage{makecell}
\usepackage{siunitx}
\usepackage{threeparttable}

\begin{document}

\title{SuperSIM+: Benchmarking Stochastic-Computing Neural Networks Based on Superconducting Josephson Devices}

\author{Yunpeng~Yao, Wenhui~Luo, 
Yirong~Kan,~\IEEEmembership{Member,~IEEE}, Nobuyuki~Yoshikawa,~\IEEEmembership{Fellow,~IEEE}, Naoki~Takeuchi,~\IEEEmembership{Member,~IEEE},
and~Olivia~Chen,~\IEEEmembership{Senior~Member,~IEEE}
\thanks{This work has been submitted to the IEEE for possible publication. Copyright may be transferred without notice, after which this version may no longer be accessible.}
\thanks{
Y. Yao is with the Department of Information Science and Technology,
Kyushu University, Fukuoka, Japan (e-mail: yunpeng.yao@c2lab.org).

W. Luo is with the Institute of Advanced Sciences, 
Yokohama National University, Yokohama, Japan (e-mail: luo-wenhui-sb@ynu.ac.jp).

Y. Kan is with the Division of Information Science,
Nara Institute of Science and Technology, Ikoma, Japan (e-mail: kan.yirong@is.naist.jp).

N. Yoshikawa is with the Department of Electrical and Computer Engineering,
Yokohama National University, Yokohama, Japan (e-mail: nyoshi@ynu.ac.jp).

N. Takeuchi is with the Department of Applied Physics, Graduate School of Engineering, Tohoku University, Sendai, Miyagi, Japan (e-mail: naoki.takeuchi.b6@tohoku.ac.jp).

O. Chen is with the Department of Advanced Information Technology,
Kyushu University, Fukuoka, Japan (e-mail: olivia@ait.kyushu-u.ac.jp).}}

\markboth{SuperSIM+ Preprint}%
{Yao \MakeLowercase{\textit{et al.}}: SuperSIM+: Benchmarking Stochastic-Computing Neural Networks Based on Superconducting Josephson Devices}

\maketitle

\begin{abstract}
Fast and accurate benchmarking of superconducting stochastic-computing neural networks (SCNNs) requires suitable hardware architectures and efficient models to evaluate the impact of stochastic circuit behavior on inference accuracy and estimate hardware performance.
In this work, we present SuperSIM+: a fast cross-layer benchmarking framework for stochastic-computing neural networks implemented with superconducting Josephson-junction circuits. 
The proposed simulator incorporates circuit-level modeling to jointly evaluate inference accuracy and latency, while also reporting hardware metrics including energy dissipation and Josephson-junction count.
The framework supports configurable parameters such as bit width, stochastic bit-stream length, benchmark datasets, network topology, crossbar size, operating frequency, and tile partitioning.
Compared with direct bit-level stochastic simulation, our framework achieves a speedup of up to 442×, with a mean inference accuracy discrepancy of 1.8\% and a standard deviation of 0.2\%.
\end{abstract}


\section{Introduction}

\IEEEpubidadjcol

Artificial intelligence, particularly deep neural networks (DNNs), has progressed rapidly and enabled breakthroughs in computer vision~\cite{khan2021machine} and natural language processing~\cite{treviso2023efficient}.
As the models scale, the computational and energy costs of DNN training and inference have increased substantially.
Conventional architectures suffer from the well-known ``memory wall'' bottleneck, where the cost of data movement increasingly dominates overall system performance~\cite{gholami2024ai}.
To address this challenge, processing-in-memory (PIM) has emerged as a promising paradigm by performing computation directly within memory arrays.  
PRIME~\cite{7551380} demonstrates a full-precision ReRAM-based PIM accelerator that integrates the computation of neural networks directly within memory arrays.
Similarly, the work in~\cite{7551379} presents a complementary metal-oxide-semiconductor (CMOS) compatible PIM design that supports high-throughput DNN inference by embedding analog multiply-and-accumulate (MAC) operations within memory crossbars.
More recently, the work in~\cite{ambrogio2023analog} demonstrates the practical potential of in-memory analog computing by mapping neural network operations to phase-change memory arrays, achieving efficient end-to-end inference for real speech-processing workloads.
Early end-to-end simulation is essential for PIM-based accelerators, as it enables designers to estimate key metrics, including performance, energy consumption, and chip area, before costly hardware implementation. 
Several neural network accelerator simulators have been developed, such as DNN+NeuroSIM~\cite{peng2019dnn+} and MNSIM~\cite{xia2017mnsim}. 
However, they offer limited flexibility in describing custom architectures. 
Meanwhile, tools such as DL-RSIM~\cite{lin2018dl}, RxNN~\cite{jain2020rxnn}, GraphRSim~\cite{nien2020graphrsim}, and MemTorch~\cite{lammie2022memtorch} mainly focus on memristor non-idealities and their influence on computational accuracy.

While these designs and simulation tools achieve functional correctness and illustrate the potential of PIM structures, they often incur substantial hardware overhead from peripheral circuits (e.g., analog-to-digital converter (ADC), digital-to-analog converter (DAC), sensing, and driving circuitry) required to support high-precision computation.
This motivates approximate computing, which trades a bounded loss of accuracy for simpler and more efficient hardware.
In particular, stochastic computing (SC)-based accelerators replace exact arithmetic with simple logic, reducing circuit complexity and potentially energy consumption at the cost of a small accuracy loss~\cite{sim2017scalable,li2017towards}.

SC is an approximate computing technique that has attracted growing interest over the past decade. 
By realizing complex functions with small logic footprints, SC has inspired a wide range of accelerator designs for artificial neural networks (ANNs)~\cite{yu2017accurate, kleyko2020density} and has led to the emergence of stochastic-computing neural networks (SCNNs)~\cite{lee2020stochastic, hu202228}.
SCNNs leverage stochastic bit-streams to perform neural network computation using simple probabilistic logic, thereby reducing the hardware complexity of arithmetic operations.
However, CMOS implementations of SCNNs face several inherent challenges. 
First, achieving sufficient precision of SCNNs requires long bit-streams, which greatly reduces energy efficiency and causes the performance gains from logic simplification to saturate quickly~\cite{alaghi2013survey}. 
Second, random number generation (RNG) accounts for a dominant portion of area and energy consumption, as high-quality and uncorrelated stochastic streams are needed for accurate computation~\cite{l2011random}. 
To address these bottlenecks, superconducting logic has attracted increasing attention, as it provides ultra-low switching energy and high-speed pulse operations~\cite{herr2011ultra}.
Several intrinsic properties of superconducting circuits naturally align with SC requirements, such as an efficient stochastic number generator (SNG)~\cite{luo2021low, luo2025true}, and a compact finite-state machine (FSM) implementation of nonlinear functions~\cite{chen2023extremely,luo2023sigmoid}.
Cai~\textit{et al.}~\cite{cai2019stochastic} first proposed an adiabatic quantum-flux-parametron (AQFP)-based DNN accelerator that leverages SC for efficient multiplication and achieved orders-of-magnitude higher energy efficiency and multi-fold throughput improvements over CMOS counterparts, highlighting the significant potential of SC for AQFP-based neural network acceleration.
Given the high fabrication costs of superconducting chips, early-stage design space exploration is indispensable for identifying efficient architectures prior to tape-out.
Existing simulation tools~\cite{chen2018neurosim, peng2020dnn} evaluate DNN accelerators in CMOS technologies.
SuperSIM~\cite{zhu2024supersim} extends this direction with a benchmarking framework for superconducting Josephson-device-based neural networks.
SuperSIM enables cross-layer evaluation of superconducting neural network accelerators by estimating hardware-level metrics such as latency, energy consumption, and area/JJ count from algorithm- and architecture-level configurations.
However, the current version of SuperSIM does not incorporate a stochastic modeling framework, thereby restricting cross-layer exploration of SCNN accelerators from the algorithm to the hardware.
Moreover, directly modeling stochastic-computing behavior at the bit level incurs substantially higher computational cost and complexity, as each operation requires processing a sequence of stochastic bits rather than a numerical value.

To address these limitations, this paper presents SuperSIM+, a simulation tool specifically designed for SCNNs to enable cross-layer algorithm–hardware evaluation for superconducting implementations.
The tool provides an integrated environment for exploring the design space of accelerators through two main components:
1) A behavioral simulator that quantizes and maps neural networks onto crossbar/tiles and evaluates inference accuracy while accounting for hardware characteristics, such as stochastic noise during bit-stream generation, MAC operation, and FSM-based activation.
2) A hardware analyzer that estimates the system-level energy, latency, and Josephson junction (JJ) counts through detailed circuit models of functional units and peripheral circuitry.
The contributions of this work are summarized as follows:  
\begin{itemize}
    \item A hardware-aware simulation framework that extends SuperSIM to support the evaluation of superconducting SCNNs.  
    \item A calibrated stochastic modeling method for SNG, probabilistic multiplication, and FSM-based accumulation/activation using measurement and SPICE data.
    \item An architecture-level mapping and cost-analysis flow that estimates accuracy, latency, energy, and JJ count under configurable crossbar/tile settings.
    \item Validation against direct bit-level stochastic simulation, demonstrating up to $442\times$ speedup with a mean accuracy discrepancy of $1.8\%$ and a standard deviation of $0.2\%$.

\end{itemize}

The proposed framework has been integrated into SuperSIM~\cite{zhu2024supersim}.
The remainder of this paper is organized as follows. Section II introduces the background of stochastic computing and superconducting logic. Section III presents the SuperSIM+ framework, including stochastic modeling, circuit mapping, and hardware evaluation. Section IV presents simulation results of SuperSIM+ and its performance evaluation. Section V discusses workload-aware accelerator design, and Section VI concludes the paper.

\begin{figure}[t]
\centering
\includegraphics[width=\columnwidth]{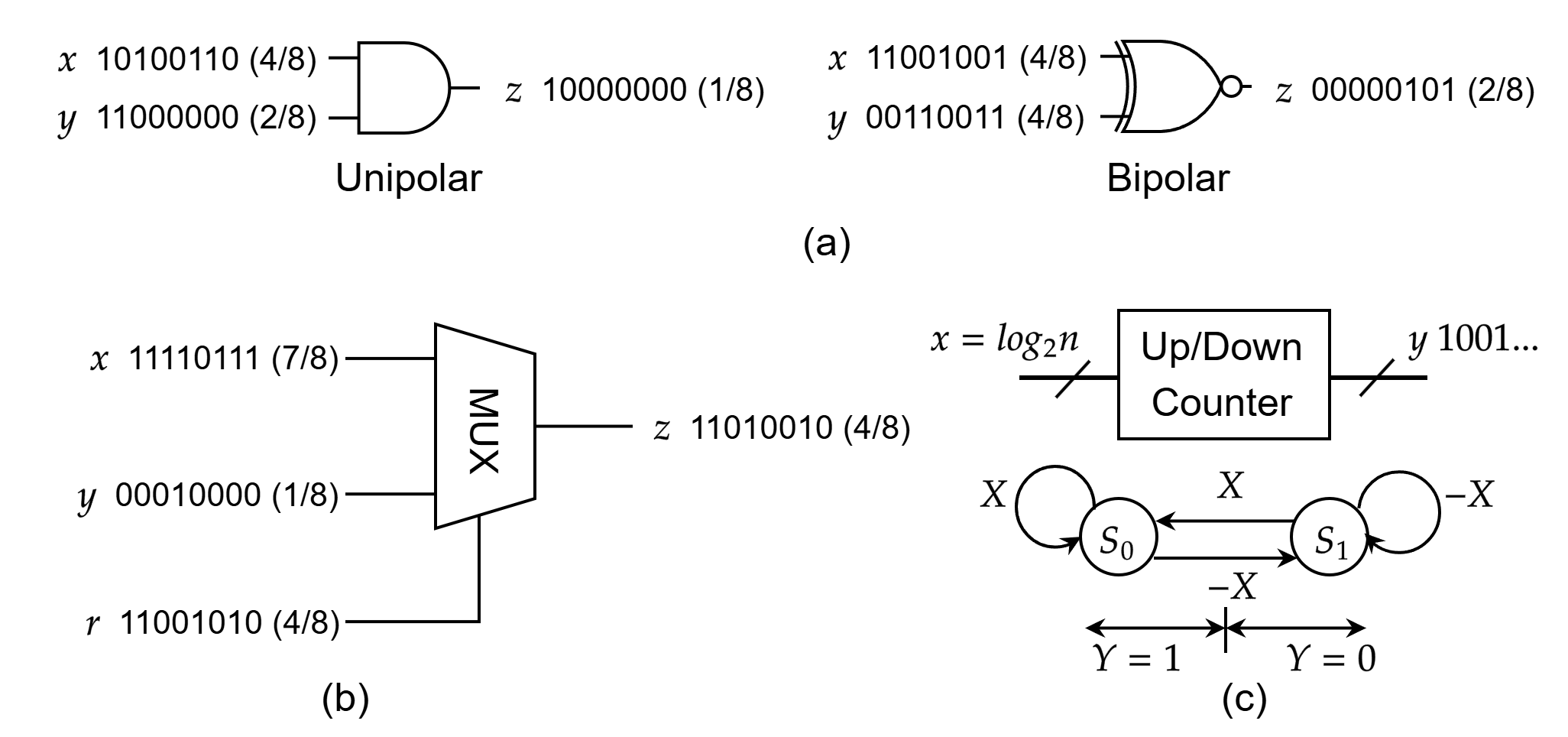}
\caption{Basic operations in stochastic computing: (a) multiplication using AND/XNOR gates for unipolar and bipolar representations; (b) scaled addition using a MUX; (c) nonlinear function approximation using an FSM-based counter.}
\label{fig:sc_mul}
\end{figure}

\section{Preliminary}

\subsection{Stochastic Computing} 
Stochastic computing represents real values using probabilistic bit-streams for computation.
In SC, a value is encoded as a fraction of ones in the bit-stream. 
Two formats are commonly used: unipolar and bipolar.
In unipolar encoding, a value $x \in [0,1]$ is represented by a random bit-stream, where each bit is a Bernoulli random variable $X \in \{0,1\}$. 
The numerical value $x$ is encoded by the probability $p$ that a bit equals one, i.e., $p(X=1)=x$.
In bipolar encoding, the represented value is $x=2p-1\in[-1,1]$.
In SC, the accuracy of the computation is strongly dependent on the length of the bit-stream~\cite{qian2008synthesis}, which typically improves with a longer bit-stream: for independent samples, the variance of the estimated probability is $p(1-p)/L$, where $L$ denotes the number of bits in the stochastic bit-stream.

A key advantage of SC is the simple hardware implementation of arithmetic operations. 
As illustrated in Fig.~\ref{fig:sc_mul}(a), multiplication in the unipolar format can be implemented by a single AND gate, since for (approximately) independent bit-streams, $p(Z=1)=p(X=1)p(Y=1)=xy$, where $Z=X\land Y$.
Similarly, multiplication can be implemented using an XNOR gate under bipolar encoding.
Scaled addition can be efficiently implemented using a multiplexer (MUX) driven by a stochastic select signal $r$ with $p(R=1)=r$~\cite{brown2002stochastic}, yielding $z=rx+(1-r)y$, as illustrated in Fig.~\ref{fig:sc_mul}(b).
Furthermore, nonlinear activation functions are commonly realized through finite-state machines (FSMs)~\cite{kim2016dynamic}, enabling compact hardware implementations of sigmoid-like operations.

By replacing costly arithmetic units with simple logic gates, SC circuits become attractive for neural network implementations due to their small hardware footprint, error tolerance, and high parallelism.
\begin{figure*}[htbp]
\centering
\includegraphics[width=\textwidth]{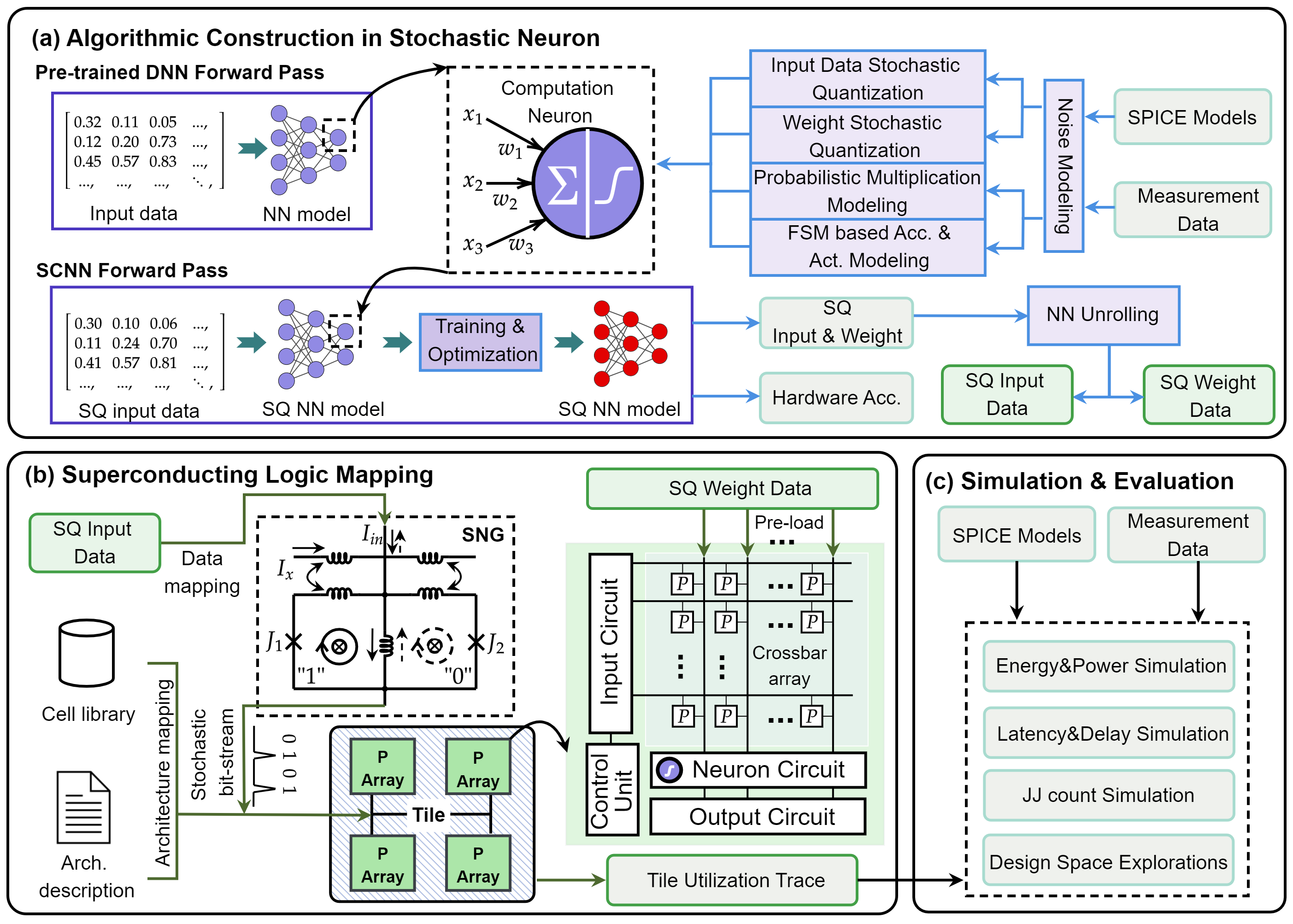}
\caption{Overall workflow of SuperSIM+: (a) algorithmic construction of SCNNs, integrating hardware-aware noise modeling driven by SPICE and measurement data; (b) mapping of stochastic bit-streams and network architectures onto superconducting circuits; and (c) chip-level evaluation including energy, latency, JJ count, and design space exploration.}
\label{fig:framework}
\end{figure*}

\subsection{Superconducting Logic}
Superconducting logic families, including adiabatic quantum-flux-parametron (AQFP)~\cite{takeuchi2013adiabatic} and single-flux-quantum (SFQ)~\cite{likharev2002rsfq}, enable ultra-low switching energy and high-speed operation, making them promising building blocks for cryogenic computing systems.

AQFP is derived from the earlier QFP logic~\cite{hosoya1991quantum} and employs adiabatic driving to minimize energy dissipation.
AQFP circuits use AC excitation currents and encode information in the polarity of a localized DC circulating current.
By introducing adiabatic switching techniques, AQFP significantly reduces energy dissipation during state transitions, achieving power consumption up to five to six orders of magnitude lower than conventional CMOS circuits~\cite{chen2019adiabatic}. 
This remarkable energy efficiency, combined with its compatibility with existing superconducting fabrication processes, makes AQFP an attractive candidate for ultra-low-power computing systems.

SFQ logic is a superconducting digital logic family that exploits the quantization of magnetic flux in a superconducting loop containing JJs~\cite{likharev2002rsfq}, where binary information is represented by the presence or absence of quantized SFQ voltage pulses. 
Logic operations are performed by manipulating these quantized pulses, and SFQ circuits can achieve picosecond-scale switching with dynamic energy of approximately $I_c\Phi_0 \sim \SI{1e-19}{J}$ per switching event~\cite{bunyk2001rsfq}.

AQFP and SFQ cell libraries and process design kits have been demonstrated in multiple superconducting fabrication technologies, including AIST's STP~\cite{nagasawa1995380} / HSTP~\cite{takeuchi2017adiabatic} processes, the DGP process~\cite{ando2017three} and MIT Lincoln Laboratory’s SFQ5ee process~\cite{tolpygo2014fabrication}. 
In addition, interface circuits bridging AC-biased adiabatic logic and pulse-based SFQ logic have been reported in~\cite{9399309}, enabling hybrid AQFP-SFQ systems~\cite{takeuchi2020scalable, takeuchi2023scalable}.
In this work, the AQFP to SFQ (A2S) interface~\cite{9399309} is used to convert stochastic bit-streams generated by AQFP into signals compatible with SFQ-based crossbars and accumulation circuits.

\section{Design Methodology}
Fig.~\ref{fig:framework} shows the proposed simulation framework for superconducting implementations of stochastic-computing neural networks.
The framework consists of three modules: (i) algorithmic construction of stochastic neurons, (ii) superconducting logic mapping, and (iii) simulation and evaluation.

\subsection{Algorithmic Construction of Stochastic Neuron}
In this work, we construct an SCNN model that captures the essential computational primitives through probabilistic representations, as shown in Fig.~\ref{fig:framework}(a).
A purely algorithmic SCNN simulation does not account for hardware non-idealities introduced by superconducting implementations, including stochastic number generation, probabilistic multiplication, accumulation, and FSM-based activation.
To address this limitation, we incorporate both experimentally measured and circuit-simulated data into our neuron-computation model, thereby enabling a more faithful representation of SCNN behavior under realistic hardware constraints.
Specifically, based on these measured and simulated results, we model the hardware-induced stochasticity at three stages of the neuron computation: stochastic quantization (SQ) of inputs and weights, probabilistic multiplication, and FSM-based accumulation and activation.
After reconstructing the stochastic neurons, the SCNN is retrained and optimized for inference.
Finally, the trained weights and the layer inputs recorded during inference are extracted and unrolled for subsequent hardware mapping.

The core modeling components involve noise modeling of stochastic numbers, probabilistic multiplications, and FSM-based accumulation-and-activation operations.

\subsubsection{Noise Modeling of Stochastic Numbers}
Using the measured SNG traces from our previous work \cite{chen2023extremely}, we perform $K=1000$ resampling trials to model the stochastic numbers for each bit-stream length $L$.
The weight statistics are obtained from SPICE simulations of the probabilistic crossbar cells.
A stochastic bit-stream of length $L$ is sampled as in Eq.~\eqref{eq:stochastic_stream}, and its sample mean $\tilde{p}_L$ is calculated as in Eq.~\eqref{eq:stochastic_mean}: 
\begin{equation}
B_L = \{b_1, b_2, \dots, b_L\}, \quad b_i \in \{0,1\},
\label{eq:stochastic_stream}
\end{equation}
\begin{equation}
\tilde{p}_L = \frac{1}{L} \sum_{i=1}^{L}  b_{i}, \quad b_{i} \sim \text{Bernoulli}(p).
\label{eq:stochastic_mean}
\end{equation}
For sufficiently large $L$, $\tilde{p}_L$ can be well approximated by a Gaussian distribution according to the central limit theorem, which allows the use of Gaussian noise terms $\epsilon$ for stochastically quantized inputs $\tilde{x}_L$ and weights $\tilde{w}_L$, as shown in Eq.~\eqref{eq:stochastic_inputs}.
\begin{equation}
\begin{aligned}
\tilde{x}_L &= p(x) + \epsilon_x, &
\epsilon_x &\sim \mathcal{N}\!\left(0, \sigma_x^2(L,p)\right), \\
\tilde{w}_L &= p(w) + \epsilon_w, &
\epsilon_w &\sim \mathcal{N}\!\left(0, \sigma_w^2(L,p)\right),
\end{aligned}
\label{eq:stochastic_inputs}
\end{equation}
where $\sigma_x^2(L,p)$ and $\sigma_w^2(L,p)$ are estimated from the $K$ resampling trials.
In addition, after noise injection, quantized values outside $[0,1]$ are clipped to $0$ and $1$; this also applies to subsequent multiplication and activation modeling.

The calibrated noise model is then injected into the network inference to approximate the behavior of stochastic quantization without explicit bit-level simulation.

\subsubsection{Noise Modeling of Probabilistic Multiplications}

In stochastic computing, multiplication is typically implemented by simple logic operations such as AND in the unipolar format or XNOR in the bipolar format.
In this work, we adopt a crossbar cell that exploits the current-dependent stochastic switching probability of Josephson junctions biased near their critical current $I_c$ to implement probability-driven multiplication.
The stochastic input stream is modulated according to the probability stored in the crossbar cell, and its behavior can be described by Eq.~\eqref{eq:prob-crossbar-expect}:
\begin{equation}
\Pr\left(y_i=1 \mid x_i\right) = p(w)\, x_i, \quad x_i, y_i \in \{0,1\},
\label{eq:prob-crossbar-expect}
\end{equation}
where $x_i$ denotes the $i$-th bit in the input stochastic stream, $y_i$ is the corresponding output bit after passing through the probabilistic crossbar cell, and $p(w)$ is the switching probability programmed into the cell.
The programmed switching probability $p(w)$ encodes the weight magnitude, while the row index in the model's weight matrix determines its sign. 
During training, the weights in odd-indexed rows are constrained to be positive and those in even-indexed rows to be nonpositive. 
This row-sign constraint enables signed multiplication without additional crossbar rows for sign encoding. 
Fixed weight signs can reduce classification accuracy~\cite{li2023learning}. Section~IV-E discusses the accuracy loss associated with this row-sign constraint.

We characterize the cell-level error statistics using SPICE-level circuit simulations (implemented with JoSIM~\cite{delport2019josim}).
We generate a reference stochastic bit-stream of length $10{,}000$. For each evaluated bit-stream length $L$, we randomly sample $K=1000$ subsequences of length $L$ to estimate the corresponding error statistics.
In this prototype evaluation, $p(w)=0.5$ is used as a representative operating point, at which the switching variance $p(w)\,[1-p(w)]$ of the cell is maximized, so that the injected noise is a conservative (upper-bound) estimate. 
The simulation results are then injected as Gaussian noise into the multiplication operation of the stochastic neuron, as shown in Eq.~\eqref{eq:stochastic_mul}:
\begin{equation}
\begin{aligned}
\tilde{y}_L
&= \tilde{x}_L\tilde{w}_L + \bar{e} + \epsilon_y,\\
\epsilon_y
&\sim \mathcal{N}\!\left(
0,\frac{1}{K-1}\sum_{k=1}^{K}(e_k-\bar{e})^2
\right),
\end{aligned}
\label{eq:stochastic_mul}
\end{equation}
where $e_k$ denotes the multiplication error observed in the $k$-th subsequence and $\bar{e} = \frac{1}{K} \sum_{k=1}^{K} e_k$ represents the mean of the errors in the sample to capture systematic bias, while $\epsilon_y$ represents the zero-mean residual fluctuation.

\subsubsection{Noise Modeling of FSM-based Accumulation and Activation}
\begin{figure}[t]
    \centering
    \includegraphics[width=\linewidth]{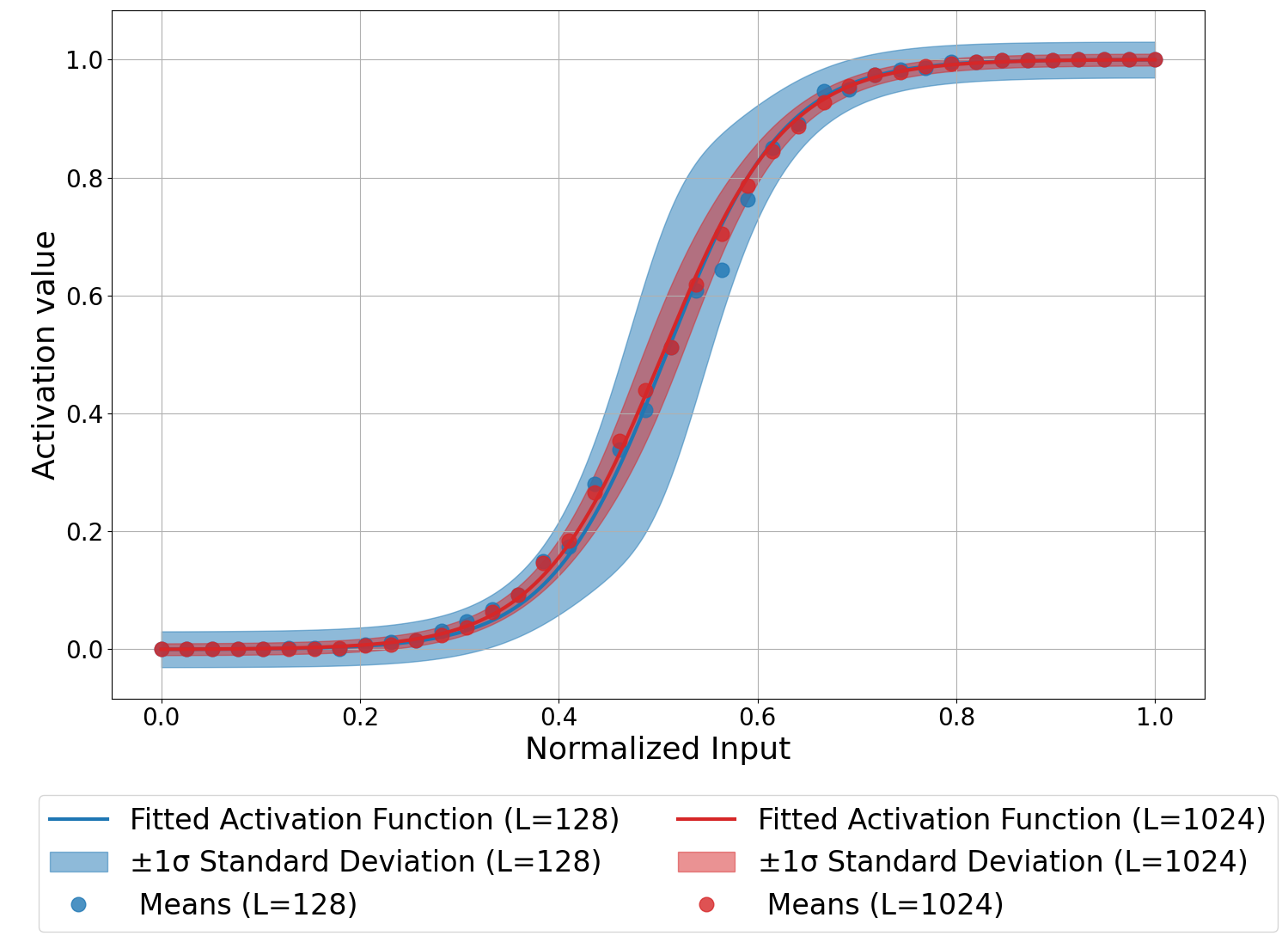}
    \caption{Fitted SFG activation functions under different bit-stream lengths with fixed FSM state count $S=8$.}
    \label{fig:sfg-L}
\par\medskip
    \includegraphics[width=\linewidth]{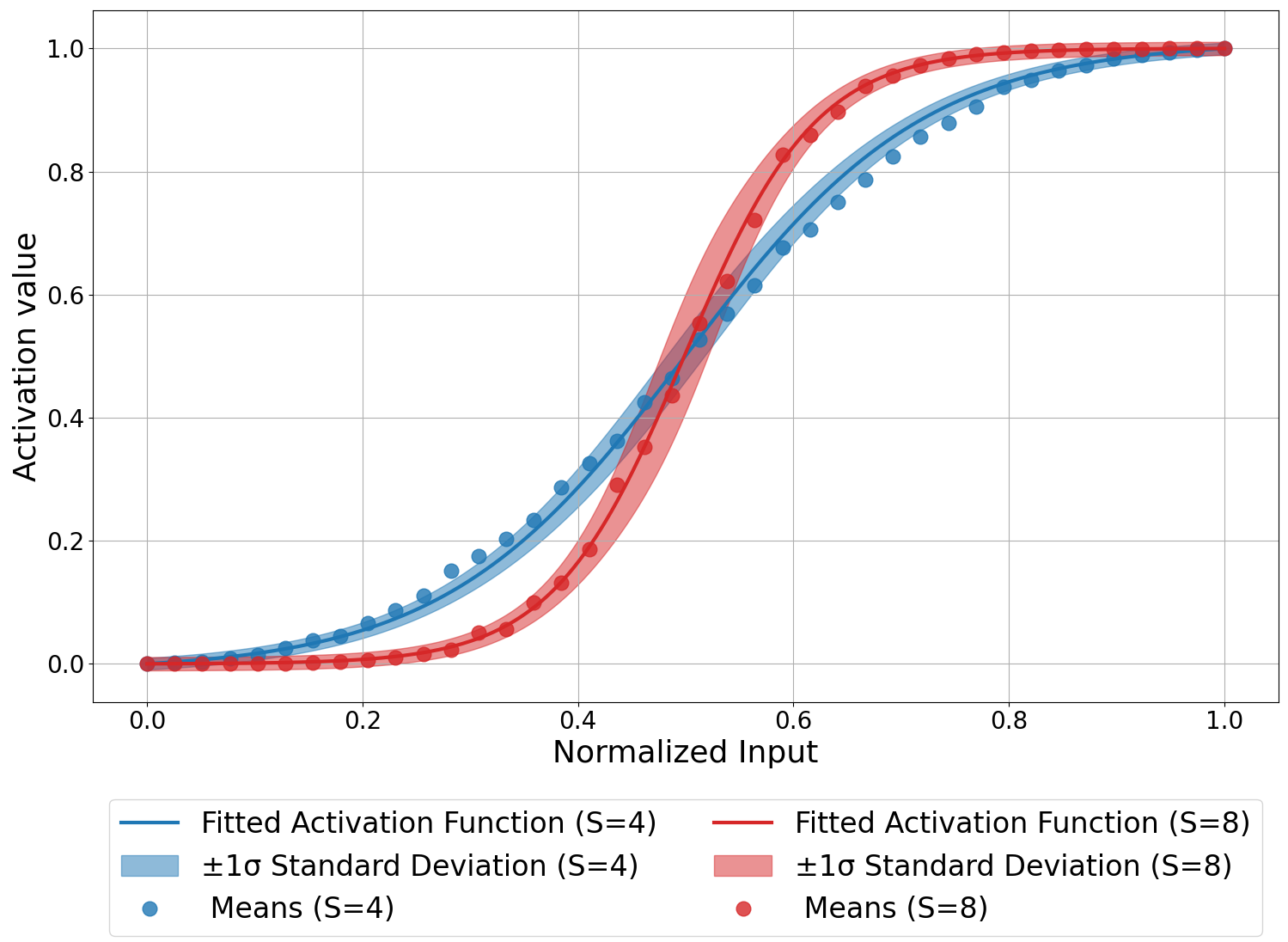}
    \caption{Fitted SFG activation functions under different FSM state counts with fixed bit-stream length $L=1024$.}
    \label{fig:sfg-S}
\end{figure}

In the proposed SFG-based unit~\cite{luo2023sigmoid}, the accumulation and activation of the neural network are performed sequentially using confluence buffer (CB) chains and the sigmoid function generator (SFG), respectively.
CB chains are used to accumulate the weighted sum by serializing the multiplication outputs.
The SFG is an FSM-based circuit for stochastic computing, which produces an output that approximates a sigmoid-like nonlinearity of the accumulated weighted sum.

To meet the timing constraint for large crossbars (will be detailed in Section~III-B), we partition the rows into groups and use a first-level accumulation chain to sum the multiplication results within each group, as shown in Fig.~\ref{fig:mac}(b) and (e).
Separate second-level accumulation chains sum the magnitudes of positive and negative products in Fig.~\ref{fig:mac}(f).
Let $\tilde{y}_{c,L}$ denote the sum of the multiplication value in chain $c$, 
Thus, $L\tilde{y}_{c,L}$ estimates the number of pulses entering its divider over $L$ cycles.
Each divider starts at zero and emits one carry pulse for every $D$ input pulses, where $D$ is the division factor ($D=16$ for the four-stage divider in Fig.~\ref{fig:mac}).
The divider maintains a cumulative count across cycles. 
Only the residual count at the end of the $L$-cycle window cannot be emitted as carry pulses to the SFG.
We estimate the signed accumulation error $\epsilon_{\mathrm{acc},L}$ by taking the difference between the terminal residues of the positive and negative chains, as shown in Eq.~\eqref{eq:tff_terminal_residue}:
\begin{equation}
\begin{aligned}
\epsilon_{\mathrm{acc},L}=\frac{1}{L}\Bigg[&\sum_{c\in+}\bigl((L\tilde{y}_{c,L})\bmod D\bigr)\\
&-\sum_{c\in-}\bigl((L\tilde{y}_{c,L})\bmod D\bigr)\Bigg],
\end{aligned}
\label{eq:tff_terminal_residue}
\end{equation}
where $c\in+$ and $c\in-$ index the positive and negative chains, respectively.
Subtracting this error $\epsilon_{\mathrm{acc},L}$ from the signed sum yields the accumulated value $\tilde{z}_L$ used in our model, shown as Eq.~\eqref{eq:cb_effective_sum}:
\begin{equation}
\tilde{z}_L=\sum_{c\in+}\tilde{y}_{c,L}-\sum_{c\in-}\tilde{y}_{c,L}-\epsilon_{\mathrm{acc},L}.
\label{eq:cb_effective_sum}
\end{equation}

The SFG model is parameterized by two key factors: bit-stream length $L$ and FSM state count $S$.
For a given $(L,S)$, the SFG output is modeled as in Eq.~\eqref{eq:sfg_model}:
\begin{equation}
F(\tilde{z}_L)
= \operatorname{clip}_{[0,1]}\!\left(
  \phi(\tilde{z}_L;\alpha_{L,S},\beta_{L,S})+\epsilon_a
\right),
\label{eq:sfg_model}
\end{equation}
where $\phi(\cdot)$ denotes a nonlinear function parameterized by $\alpha_{L,S}$ and $\beta_{L,S}$, and $\epsilon_a$ represents the trial-to-trial variation about the fitted curve.
We model $\phi(\cdot)$ as a logistic function, as in Eq.~\eqref{eq:sfg_nl}:
\begin{equation}
\phi(\tilde{z}_L;\alpha_{L,S},\beta_{L,S})
= \frac{1}{1+\exp\!\left[-\alpha_{L,S}
  (\tilde{z}_L-\beta_{L,S})\right]}.
\label{eq:sfg_nl}
\end{equation}
The coefficients $\alpha_{L, S}$ and $\beta_{L, S}$ are obtained by fitting to SPICE-level simulation traces, ensuring that the modeled curve matches the circuit behavior for each bit-stream length and FSM state count.
The variation term is modeled as in Eq.~\eqref{eq:sfg_err}:
\begin{equation}
\epsilon_a \sim
\mathcal{N}\!\left(0,\sigma^2_{L,S}(\tilde{z}_L)\right),
\label{eq:sfg_err}
\end{equation}
where $\sigma^{2}_{L,S}(\tilde{z}_L)$ is empirically characterized by a Gaussian-shaped function $a_{L,S}e^{-b_{L,S}(\tilde{z}_L-0.5)^2}+c_{L,S}$, with parameters $a_{L,S}$, $b_{L,S}$, and $c_{L,S}$ fitted for each configuration $(L,S)$.
Empirically, the sample mean of the SFG outputs over $K=1000$ trials closely follows the fitted nonlinearity $\phi(\cdot)$ across input probabilities, as illustrated in Fig.~\ref{fig:sfg-L} and Fig.~\ref{fig:sfg-S}.
Fig.~\ref{fig:sfg-L} illustrates the behavior of the FSM-based activation function for different bit-stream lengths ($L=128$ and $L=1024$). 
Similarly, Fig.~\ref{fig:sfg-S} depicts the function's response for varying FSM states ($S=4$ and $S=8$).
The activation function of each neuron is therefore configured according to the FSM state count $S$ of the SFG and the bit-stream length $L$.
The resulting algorithmic model provides a hardware-aware approximation of SCNN inference, allowing users to estimate the impact of circuit behavior on network accuracy without large-scale circuit simulation.

The following subsection maps this algorithmic model onto superconducting logic circuits.

\subsection{Superconducting Logic Circuit Mapping}

Hardware analysis starts with building an integrated-circuit-level model of the accelerator, in which algorithm-level SCNN operations are mapped onto superconducting logic circuits.
As illustrated in Fig.~\ref{fig:framework}(b), based on the cell library~\cite{yorozu2002single,takeuchi2017adiabatic} and user-defined architecture specifications, the simulator constructs the target SCNN architecture by configuring key parameters such as crossbar size, array count, operating frequency, and SC bit-stream length.
The SQ weights within the SCNN blocks are unrolled and pre-loaded into the Pcells, where the number of programmed columns corresponds to the number of neuron channels.
During inference, stochastic bit-streams generated by the SNG are converted into SFQ pulse streams via the AQFP-SFQ interface and applied to the crossbar to perform probabilistic multiplication.
The column outputs are then merged by CBs and forwarded to the SFG, completing accumulation and activation for forward inference.
Following prior work~\cite{zhu2024supersim}, if the size of a weight matrix exceeds the capacity of a single tile, we partition it into multiple stages and execute them sequentially across phases.
Upon completion of the inference execution, SuperSIM+ extracts a tile utilization trace that records the device activity.

\begin{figure}[!htb]
\centering
\includegraphics[width=\linewidth]{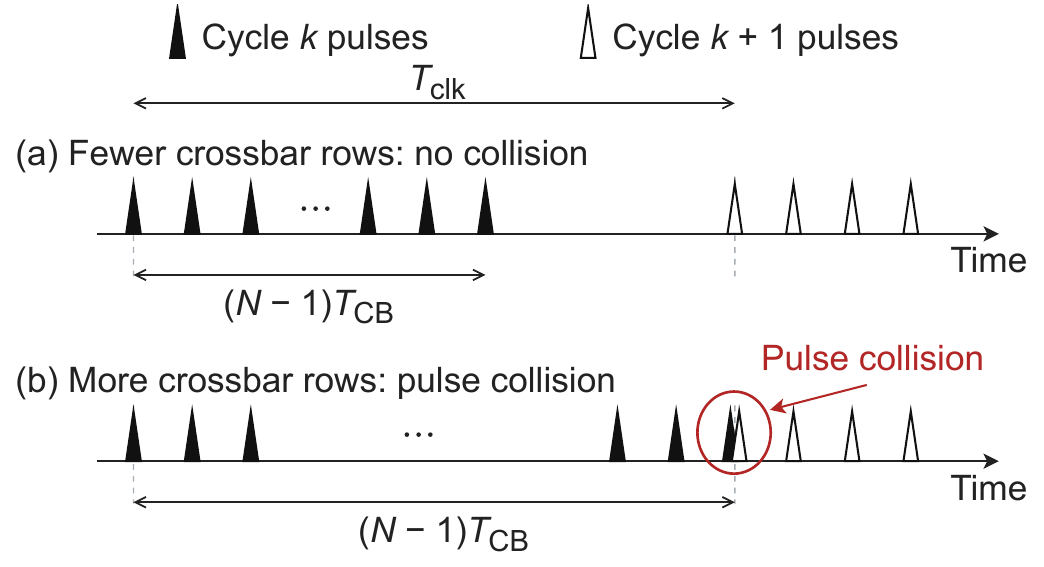}
\caption{CB-chain output timing: (a) Fewer crossbar rows while maintaining a safe temporal gap; (b) more crossbar rows with a pulse collision between successive SNG cycles. Filled and hollow pulses originate from cycles $k$ and $k+1$, respectively.}
\label{fig:cb-chain-timing}
\end{figure}

\begin{figure*}[!t]
\centering
\includegraphics[width=1\textwidth]{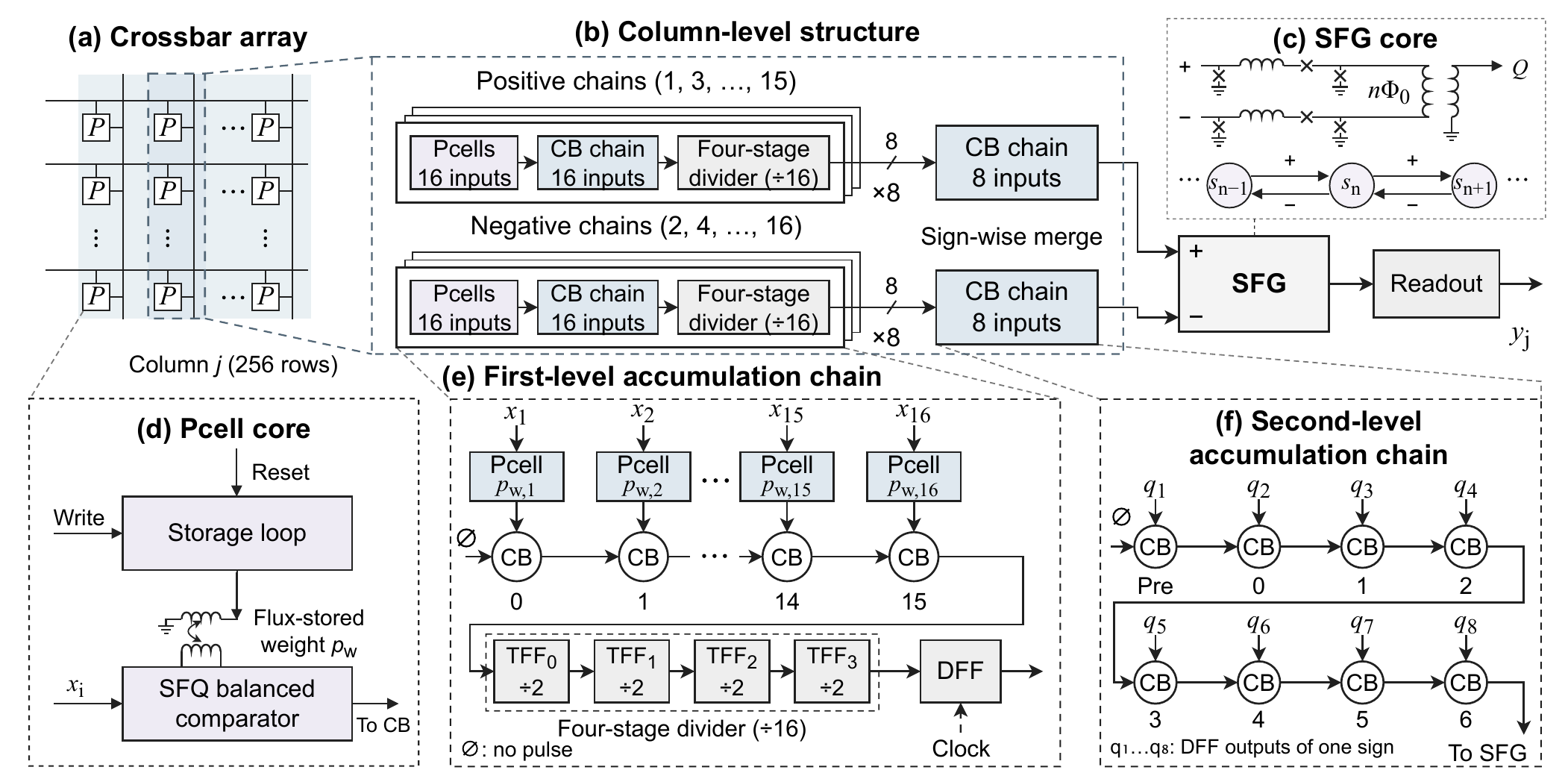}
\caption{Architecture of a 256-input crossbar column. (a) Crossbar array with column $j$ highlighted. (b) Column-level structure: the 256 Pcell outputs are partitioned into 16 groups of 16; odd-numbered groups form positive chains and even-numbered groups form negative chains. (c) SFG core for activation. (d) Pcell core for programmable probabilistic multiplication. (e) First-level accumulation with a four-stage divider ($\div 16$) and DFF. (f) Second-level accumulation of eight DFF outputs of the same sign.}
\label{fig:mac}
\end{figure*}

Increasing the number of crossbar rows enables more parallel multiplications per column and can improve computational throughput. 
However, directly merging more row outputs also lengthens the serial CB chain and increases the spread of pulse arrival times.
Pulses from successive SNG cycles may then reach a CB too closely, causing event loss, as illustrated in Fig.~\ref{fig:cb-chain-timing}. 
For a serial CB accumulation chain with \(N\) input rows and a propagation delay of \(T_{\mathrm{CB}}\) per CB, the nominal time interval between the first and last output pulses is \((N-1)T_{\mathrm{CB}}\). 
To maintain sufficient temporal separation between pulse sequences generated in consecutive clock cycles, the following timing constraint must be satisfied:
\begin{equation}
(N-1)T_{\mathrm{CB}}+T_{\mathrm{safe}}\leq T_{\mathrm{clk}},
\label{eq:cb-chain-bound}
\end{equation}
where \(T_{\mathrm{clk}}\) denotes the clock period and \(T_{\mathrm{safe}}\) represents a safety margin that ensures the minimum required pulse spacing while accommodating timing uncertainties. 
In this work, we set \(T_{\mathrm{safe}}=T_{\mathrm{CB}}\), simplifying the constraint to:
\begin{equation}
NT_{\mathrm{CB}}\leq T_{\mathrm{clk}}.
\label{eq:cb-chain-simplified}
\end{equation}
To satisfy this timing constraint without reducing the operating frequency of the system, we adopt a hierarchical accumulation architecture with grouped frequency division, in which a long CB chain is partitioned into shorter first-level accumulation chains, followed by frequency dividers that reduce the pulse rate and subsequently merge through second-level accumulation chains.
For example, Fig.~\ref{fig:mac} illustrates a 256-row crossbar architecture with \(T_{\mathrm{CB}}=12.3\,\mathrm{ps}\) and \(T_{\mathrm{clk}}=200\,\mathrm{ps}\). 
Since Eq.~\eqref{eq:cb-chain-simplified} yields $N\leq\lfloor T_{\mathrm{clk}}/T_{\mathrm{CB}}\rfloor=16$, the proposed tool automatically partitions the 256 Pcells in each column into 16 first-level accumulation chains, each consisting of 16 CBs.
The odd- and even-indexed chains are assigned to the positive and negative accumulation paths, respectively.
Each first-level CB chain is followed by a four-stage frequency divider implemented using SFQ toggle flip-flops (TFFs).
The divider generates one carry pulse for every 16 incoming pulses while retaining the residual count for subsequent accumulation, and is reset only after completing the $L$-bit accumulation.
The resulting carry pulses are then synchronized using D flip-flops (DFFs). 
Subsequently, two second-level accumulation chains, each comprising eight CBs, independently combine the carry pulses from the positive and negative paths. 
Finally, the accumulated pulses are fed into the SFG for activation, where each pulse at the positive (negative) port increments (decrements) the FSM state by one, subject to the upper (lower) state limit.

The resulting crossbar architecture is then incorporated into the SuperSIM+ evaluation framework. 
By integrating tile utilization traces with SPICE-based circuit models and experimental measurement data, SuperSIM+ evaluates the overall architectural performance, as illustrated in Fig.~\ref{fig:framework}(c) and is further detailed in the following section.

\subsection{Hardware Performance Assessment}

After constructing SCNN and mapping its data flow to the circuit-level architecture, the proposed simulator performs a quantitative chip-level evaluation based on the mapping configuration, reporting total energy, end-to-end latency, and Josephson-junction count.

\subsubsection{Energy Dissipation Assessment}

Energy consumption is estimated from a pre-characterized energy library of superconducting building blocks using AIST’s HSTP~\cite{takeuchi2017adiabatic,ayala2020semi}.
For SFQ gates, device data are collected from the CONNECT cell library modified for the AIST HSTP process~\cite{yorozu2002single}.
The total energy dissipation for a single network inference is calculated as the sum of the contributions from the AQFP and SFQ logic, as expressed in Eq.~\eqref{eq_eng}:
\begin{equation}
E_{total} = E_{AQFP} + E_{SFQ},
\label{eq_eng}
\end{equation}
where $E_{AQFP}$ denotes the energy cost of AQFP-based SNGs, and $E_{SFQ}$ represents that of circuits based on SFQ, including CBs, crossbar Pcells, TFF, DFF, SFGs, and A2S interfaces.
Given that the energy dissipation of SFQ logic (even efficient variants like ERSFQ~\cite{mukhanov2011energy}) remains two orders of magnitude higher than that of AQFP, hybrid A2S interfaces are treated as SFQ-based circuits, with energy calculations based solely on their Josephson transmission line (JTL) part.

The energy cost of the AQFP-based circuit is estimated using the energy extraction method detailed in our prior work~\cite{chen2019adiabatic}. 
The target AQFP cell, namely the device under test (DUT), is connected to auxiliary buffers to measure the entire excitation energy. 
Subsequently, the target cell's energy $E_{DUT}$ is obtained by subtracting the energy consumption of these buffers $E_{auxiliary}$ from the total $E_{entire}$, as expressed in Eq.~\eqref{eq_aqfp_EDUT}.
\begin{equation}
E_{DUT} = E_{entire} - E_{auxiliary},
\label{eq_aqfp_EDUT}
\end{equation}
Accordingly, the total energy cost for the AQFP-based SNGs is given by:
\begin{equation}
E_{AQFP} = E_{DUT(SNG)} \times N_{SNG} \times N_{cycles},
\label{eq_aqfp}
\end{equation}
where $E_{DUT(SNG)}$ denotes the energy consumption per cycle for an SNG, $N_{SNG}$ represents the total number of SNGs in the tile, and $N_{cycles}$ is the number of clock cycles required to generate a stochastic bit-stream of a specified length.
In particular, the proposed simulator computes energy consumption based on the full tile capacity for the SNGs, rather than on the actual SNGs activated during a single inference.
Since AQFP cells at the same pipeline stage share a unified excitation current (serving as both power and clock), all SNGs in a tile consume energy simultaneously, independent of whether they receive input data.

Since the static bias power dominates the dynamic switching energy in the considered SFQ implementation, the current model accounts for static bias energy and neglects dynamic switching energy as a second-order contribution~\cite{mukhanov2011energy}.
The static energy consumption of SFQ-based circuits is calculated following the model in \cite{mukhanov2011energy} as expressed in Eq.~\eqref{eq_sfq_static_energy}.
\begin{equation}
E_{SFQ} =  N_{JJ} \times I_b \times V_b \times T_{total},
\label{eq_sfq_static_energy}
\end{equation}
where $N_{JJ}$ is the total number of Josephson junctions in SFQ circuits, $I_b$ is the DC bias current through the junctions, $V_b$ is the DC bias voltage, and $T_{total}$ represents the total latency of the system.

\subsubsection{Latency Assessment}

The end-to-end latency is defined as the total time from weight initialization to the completion of computation across all neural network layers.
The total latency sums the initialization, generation, and computation contributions over sequential mapping stages, as expressed in Eq.~\eqref{eq_time}: 
\begin{equation}
T_{total}=\sum_{s=1}^{N_{\mathrm{stage}}}\left(T_{init,s}+T_{gen,s}+T_{com,s}\right),
\label{eq_time}
\end{equation}
where $T_{init}=T_{\mathrm{reset}}+T_{\mathrm{write}}$ denotes the reset-and-write latency.
$T_{gen}$ is the stochastic bit-stream generation time, and $T_{com}$ is the longest-path latency of MAC and activation. 
A stage $s$ denotes one sequential weight-tile configuration. 
When the weight matrix exceeds the crossbar capacity, the remaining weight blocks are initialized and processed in subsequent stages to complete the remaining computations.
For example, with $2\times2$ arrays of $256\times256$ crossbars, the evaluated LeNet-5 and VGG-8 mappings require 2 and 8 stages, respectively.
Because the SNG and A2S interface operate within two consecutive phases of the four-phase clock, their combined latency is less than one clock period $T_{clk}$, and the generation time of one bit-stream, $T_{gen}$, can be expressed as:
\begin{equation}
T_{gen} = T_{clk} \times N_{cycles},
\label{eq_latency_gen}
\end{equation}
where $T_{clk}$ is the period of the AC power and $N_{cycles}$ denotes the number of clock cycles required to generate a bit-stream with a specific bit length.

The computation latency $T_{com}$ comprises the longest-path latency of MAC and activation:
\begin{equation}
\begin{aligned} T_{com} ={}& T_{mul} + N_{\mathrm{CB},1}T_{\mathrm{CB}} + T_{\mathrm{div}} \\ & + T_{\mathrm{DFF}} + N_{\mathrm{CB},2}T_{\mathrm{CB}} + T_{act}, \end{aligned}
\label{eq_latency_com}
\end{equation}
where $T_{mul}$ and $T_{act}$ are the Pcell multiplication and SFG activation latencies, respectively. $N_{\mathrm{CB},1}$ and $N_{\mathrm{CB},2}$ denote the number of first- and second-level CBs, and $T_{\mathrm{CB}}$ is the per-CB delay. $T_{\mathrm{div}}$ and $T_{\mathrm{DFF}}$ are the delays of the four-stage TFF divider and DFF synchronization, respectively.

\begin{figure}[!htbp]
\centering
\includegraphics[width=1\linewidth]{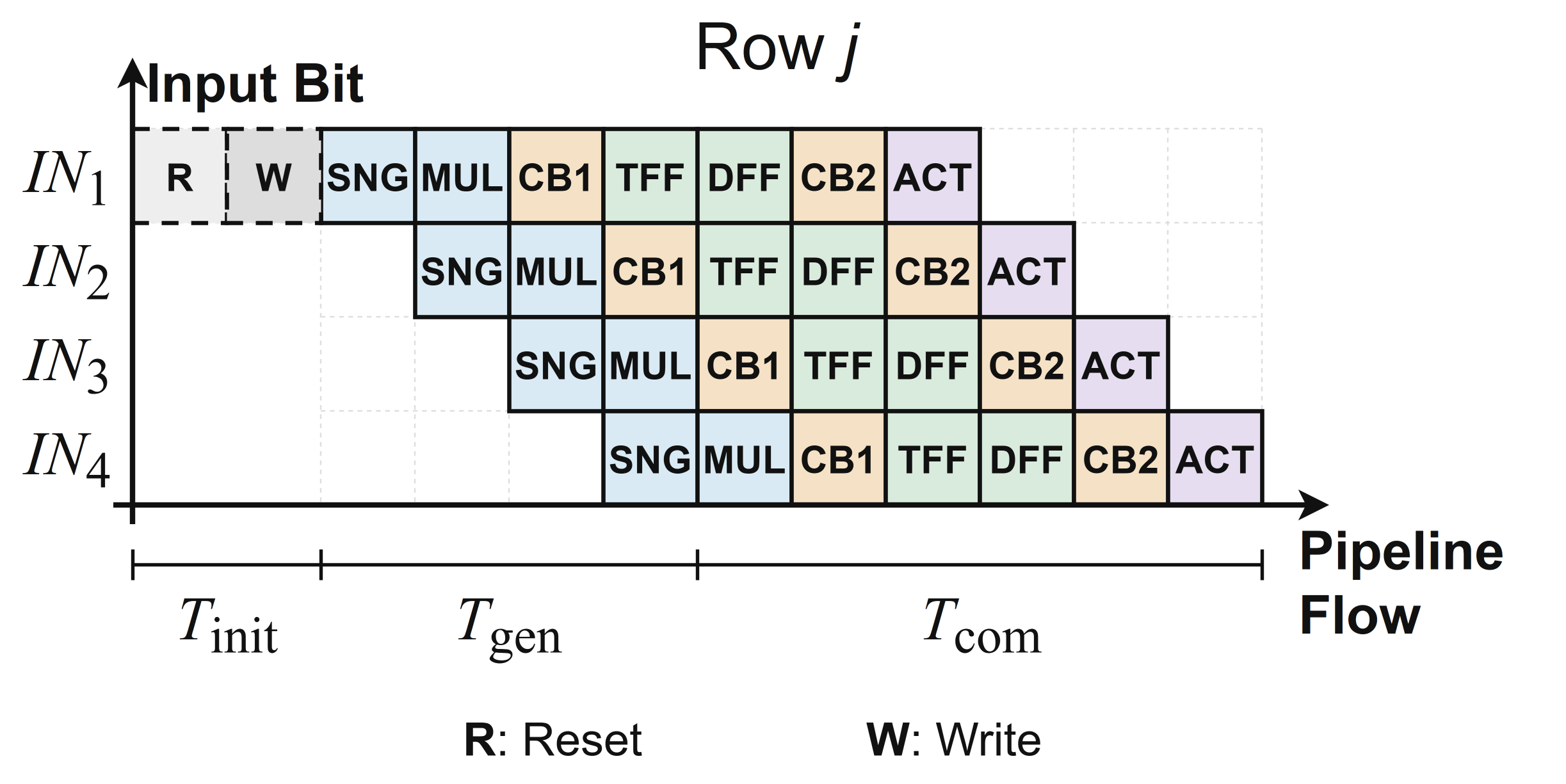}
\caption{Illustrative pipeline for row $j$, where $IN_i$ denotes its $i$-th input bit. Reset and write operations (dashed cells) precede bit-stream generation and constitute $T_{init}$.}
\label{Fig:Delay_Analyse}
\end{figure}

Fig.~\ref{Fig:Delay_Analyse} illustrates the execution pipeline for four input bits in row $j$ under the hierarchical accumulation architecture.

\subsubsection{Josephson Junction Count Assessment}
The simulator computes the total JJ count based on the user's array specifications, including the crossbar row size $N_{row}$, the crossbar column size $N_{col}$, and the topology.
The calculation sums the product of the instance counts $N^{m}$ and its corresponding unit junction costs $N_{JJ}^{m}$ across all modules as expressed in Eq.~\eqref{eq_jj_total}:
\begin{equation} N_{JJ}^{total} = \sum_{m \in \mathcal{M}} \left( N^{m}\times N_{JJ}^{m} \right) \label{eq_jj_total}. \end{equation}
The Josephson junction count for each circuit ($N_{JJ}^{m}$) is extracted based on physical layout design data from the AQFP and SFQ standard cell libraries \cite{ayala2020semi,yorozu2002single}.
The number of module instances $N^{m}$ required for the target architecture is calculated as follows:
\begin{equation}
N^{m} \propto
\begin{cases} 
N_{col} & \text{if } m \in \{\text{TFF, DFF, SFG}\} \\
N_{row} \times N_{col} & \text{if } m \in \{\text{SNG, Pcell, CB, A2S}\}.
\end{cases}
\label{eq_scaling}
\end{equation}

\begin{table*}[htbp]
\centering
\caption{Neural network models and datasets used in the experiments}
\label{tab:models_datasets}
\begin{tabular}{ccccccc}
\toprule
\textbf{Model} & \textbf{Validation Dataset} & \textbf{Input Size} & \textbf{\#Params} & \textbf{\#Conv} & \textbf{\#FC} & \textbf{\#Act} \\
\midrule
LeNet-5        & MNIST/CIFAR-10           & $1 \times 28 \times 28/3 \times 32 \times 32$ & 0.09M      & 2 & 3 & 4 \\
VGG-8          & MNIST/CIFAR-10        & $1 \times 28 \times 28/3 \times 32 \times 32$ & 12.9M     & 6 & 2 & 7 \\
DenseNet-40    & MNIST/CIFAR-10        & $1 \times 28 \times 28/3 \times 32 \times 32$ & 0.47M   & 39 & 1 & 39 \\
\bottomrule
\end{tabular}
\end{table*}

\section{Experimental Results}

\subsection{Set-up}

To evaluate the proposed SCNN benchmarking framework, we adopt three representative neural network models on the MNIST and CIFAR-10 datasets: LeNet-5~\cite{726791}, VGG-8~\cite{simonyan2014very}, and DenseNet-40~\cite{huang2017densely}. 
These models span shallow and deep architectures with the number of parameters (\#Params) ranging from $90K$ to $12.9M$, as summarized in Table~\ref{tab:models_datasets}, which also reports the number of convolution layers (\#Conv), fully connected layers (\#FC), and activation layers (\#Act) for each model.
In addition, the stochastic bit-stream data are derived from real measurement results presented in~\cite{chen2023extremely}.
Inference accuracy is evaluated on an NVIDIA GeForce RTX 4060 GPU. The SNG and A2S interface are driven by 5\,GHz excitation. The main SFQ circuits use $V_b=2.5\,\mathrm{mV}$, while CBs use $V_b=2.1\,\mathrm{mV}$. The circuits are modeled using the AIST HSTP process with $J_c=10\,\mathrm{kA/cm^2}$.

\subsection{Architectural Simulation}
\begin{figure}[!htbp]
\centering
\includegraphics[width=1\linewidth]{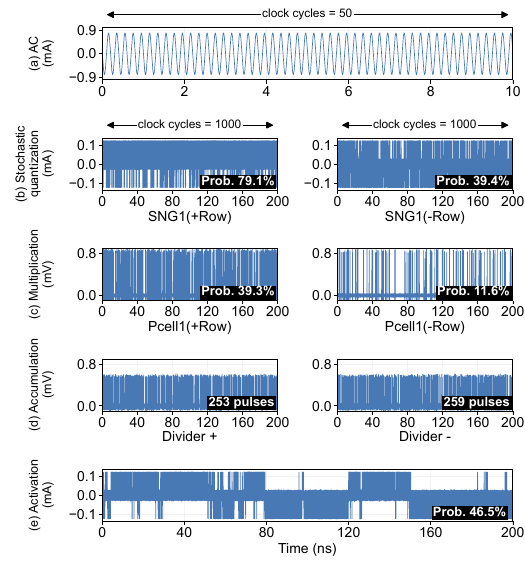}
\caption{Representative circuit-simulation waveforms for the single-column crossbar test configuration: (a) AC excitation clock waveform; (b) stochastic quantization results generated by the first SNG in each positive and negative path; (c) probabilistic multiplication results produced by the first Pcell in each path; (d) total accumulation results generated by divider(+) and divider(-); and (e) nonlinear activation result generated by SFG.}
\label{fig:analog-sim}
\end{figure}

To evaluate the functional correctness of the proposed architecture, we performed circuit simulations of an eight-row, single-column crossbar with four Pcells in each of the positive and negative accumulation paths and a two-stage divider ($\div 4$), using 1000-cycle input bit-streams at 5~GHz, as shown in Fig.~\ref{fig:analog-sim}.
The multiplication waveforms show only the first Pcell in each path, while the settings of all Pcells are listed in Table~\ref{tab:crossbar-input-weight}.
The mean absolute deviations of the stochastic quantization, multiplication, and activation output probabilities from their ideal algorithmic values are $0.35\%$, $0.84\%$, and $0.05\%$, respectively.
The pulses remaining in the positive and negative path dividers are $1$ and $3$, respectively.

\begin{table}[!t]
\centering
\caption{Ideal Input and Weight Probabilities.}
\label{tab:crossbar-input-weight}
\begin{tabular}{ccccc}
\toprule
\multirow{2}{*}{Pcell index} & \multicolumn{2}{c}{Positive path} & \multicolumn{2}{c}{Negative path} \\
\cmidrule(lr){2-3}\cmidrule(lr){4-5}
 & Input & Weight & Input & Weight \\
\midrule
1 & 0.8 & 0.5 & 0.4 & 0.3 \\
2 & 0.3 & 0.3 & 0.9 & 0.4 \\
3 & 0.8 & 0.2 & 0.7 & 0.6 \\
4 & 0.7 & 0.5 & 0.6 & 0.2 \\
\bottomrule
\end{tabular}
\end{table}

\subsection{Overall Comparison among Different Designs}
In this section, we provide a comprehensive comparison and analysis between the adopted SCNN architecture (configured with $2 \times 2$ arrays of $256 \times 256$ crossbars) and other advanced designs, based on simulation results for accuracy, energy efficiency, and throughput, as shown in Table~\ref{tab:cifar10 ppa}. 
A multiply--accumulate (MAC) operation consists of one multiplication and one addition and is counted as two operations, independent of the bit-stream length $L$.
Several representative accelerators are selected for comparison in different quantization schemes, model backbones, and technology platforms, including DDN~\cite{chen2014dadiannao}, 8TCIM~\cite{yu202265}, Parallel SC~\cite{frasser2022fully}, SuperSIM~\cite{zhu2024supersim}, and SuperBNN~\cite{li2023superbnn}.

Compared with AQFP-based approximate computing architectures discussed in SuperBNN and SuperSIM, the hybrid SFQ–AQFP SCNN architecture exhibits clear trade-offs as revealed by simulations.
Specifically, SCNN achieves a substantial speedup, providing approximately $73\times$ and $14{,}250\times$ higher throughput, while exhibiting $279\times$ and $1{,}743\times$ lower energy efficiency in terms of TOPS/W (w/o cooling) with $L=1024$, respectively.
By leveraging PIM architecture and low-latency computing circuits (crossbar cells, CBs, and SFGs), SCNN architecture exhibits a throughput advantage.
Because AQFP gates are clocked and powered by multi-phase AC excitation currents, every additional logic stage adds clock-phase latency; the deep peripheral circuitry in SuperBNN and SuperSIM (e.g., counters, adders, shift registers, and approximate parallel counters (APCs)) therefore directly leads to higher latency.
SuperBNN and SuperSIM are more energy-efficient because the SCNN architecture relies on SFQ circuits (crossbar cells, CBs, JTLs, and SFGs) to perform network inference, which inherently consumes more power than AQFP technology.

Compared to the 8TCIM BNN design based on CMOS, the superconducting SCNN architecture delivers approximately $86\times$ higher TOPS/W (w/o cooling) with a $3.1 \%$ gain in inference accuracy.
Furthermore, compared to full-precision CMOS-based digital DNN accelerators, the proposed superconducting SCNN architecture delivers approximately $4{,}857\times$ higher TOPS/W (w/o cooling) with a $2.3\%$ loss in inference accuracy.
Parallel SC is a novel SCNN architecture implemented in CMOS technology.
It achieves a high throughput of $320$ images/ms but a low energy efficiency of $0.37$ TOPS/W (w/o cooling), which is $3{,}676\times$ lower than that of the superconducting SCNN.
Its high throughput is attributed to a short bit-stream representation ($L=256$), at the cost of a significant degradation in inference accuracy to $81.0\%$.

\begin{table*}[htbp]
\centering
\begin{threeparttable}\caption{Comparison of different designs tested on CIFAR-10}
\begin{tabular}{l c c c c c c}
\toprule
Design & Scheme & Model & Platform & Accuracy (\%) & \makecell{Energy efficiency w/o cooling\\(TOPS/W)} & \makecell{Throughput \\(images/ms)} \\
\midrule
DDN\cite{chen2014dadiannao} & FP32 & VGG-Small & CMOS & 92.5 & 0.28 & -- \\
8TCIM\cite{yu202265} & Binary & VGG9 & CMOS & 87.1 & 15.8 & -- \\
Parallel SC\cite{frasser2022fully} & Stochastic $(L=2^{8})$ & VGG6 & CMOS & 81.0 & 0.37 & 320 \\
SuperSIM\cite{zhu2024supersim} & INT8 & VGG-8 & AQFP & 90.1 & $2.37 \times 10^{6}$ & 0.02 \\
SuperBNN\cite{li2023superbnn} & Binary & VGG-Small & AQFP & 90.6 & $3.8 \times 10^{5}$ & 3.9 \\
This work & Stochastic $(L=2^{10})$ & VGG-8\tnote{1} & AQFP+SFQ & 90.2 & $1.36 \times 10^{3}$ & 285 \\
This work & Stochastic $(L=2^{11})$ & VGG-8\tnote{1} & AQFP+SFQ & 91.2 & $0.93 \times 10^{3}$ & 194 \\
\bottomrule
\end{tabular}
\begin{tablenotes}[flushleft]\footnotesize\item[1] Our VGG-8 configuration is based on SuperSIM~\cite{zhu2024supersim}, as complete architectural details of the other compared models were unavailable to us.\end{tablenotes}\label{tab:cifar10 ppa}\end{threeparttable}
\end{table*}

\subsection{Circuit-Level Evaluation and Analysis}
In this section, we present a detailed hardware-performance breakdown of the SCNN architecture using SuperSIM+.
Based on their functions, the key units are categorized as stochastic quantization (SNG and A2S interface), multiplication (Pcell, including weight reset and write), accumulation (two-level CB chains, TFF dividers, and DFFs), and activation (SFG).
The analysis includes energy consumption, latency, and the distribution of Josephson junctions.

\begin{figure*}[tp]
\centering
\includegraphics[width=1\linewidth]{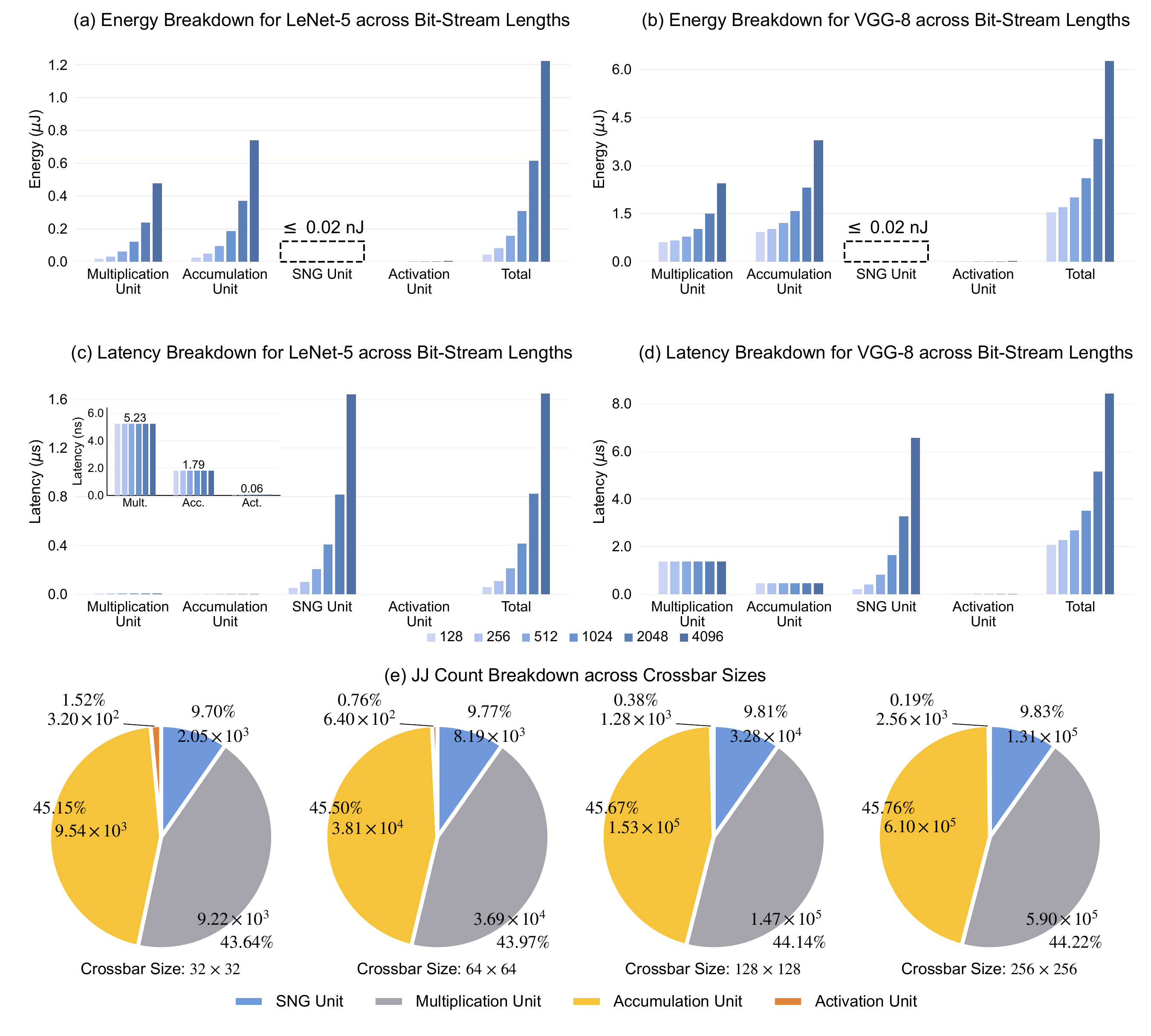}
\caption{Hardware performance metrics obtained from SuperSIM+ for the SCNN architecture configured with a 2 × 2 array of 256 × 256 crossbars in (a)–(d).
(a) Energy breakdown of function units for LeNet-5 across different bit-stream lengths.
(b) Energy breakdown of function units for VGG-8 across different bit-stream lengths.
(c) Latency breakdown of function units for LeNet-5 across different bit-stream lengths.
(d) Latency breakdown of function units for VGG-8 across different bit-stream lengths.
(e) JJ count breakdown across various crossbar sizes.}
\label{fig:performance_metrics_bl}
\end{figure*}

\subsubsection{Energy Consumption Breakdown Analysis}
The energy consumption evaluation was conducted for per-image inference on LeNet-5 and VGG-8 at different bit-stream lengths, as shown in Figs.~\ref{fig:performance_metrics_bl}(a) and (b).
The simulation results indicate a clear upward trend in total energy consumption as the bit-stream length increases from $128$ to $4096$.
Specifically, energy consumption rises from approximately $0.04\,\mu\text{J}$ to $1.22\,\mu\text{J}$ for LeNet-5 and from $1.54\,\mu\text{J}$ to $6.27\,\mu\text{J}$ for VGG-8.
Among these functional units, about $99.6\%$ of the total energy is consumed by the multiplication and accumulation units.
In contrast, the SNG and activation units together contribute about $0.4\%$ of the total energy consumption.

\subsubsection{Latency Breakdown Analysis}

Similarly to the energy breakdown analysis, Figs.~\ref{fig:performance_metrics_bl} (c) and (d) present the latency breakdown for LeNet-5 and VGG-8 at different bit-stream lengths.
Across both shallow (LeNet-5) and deeper (VGG-8) networks, the end-to-end latency increases with the bit-stream length.
The total latency of the LeNet-5 model increases from $58.30 \,\text{ns}$ at $L=128$ to $1645.50 \,\text{ns}$ at $L=4096$. 
The total latency of the VGG-8 model increases from $2.07\,\mu\text{s}$ at $L=128$ to $8.42\,\mu\text{s}$ at $L=4096$.
The latency of the SNG unit exhibits an approximately linear growth with the length of the bit-stream, and accounts for a larger proportion of the total latency in LeNet-5 than in VGG-8.
At a bit length of $4096$, the latency of the SNG unit accounts for approximately $99.6\%$ of the total latency in LeNet-5, while it represents approximately $77.9\%$ in VGG-8.
The proposed simulator results show how the architecture's latency overhead varies across networks.
At $L=4096$, the multiplication and activation units together account for $0.32\%$ of the total latency in LeNet-5, increasing to $16.53\%$ in the deeper VGG-8 network with more weights.
This is mainly because LeNet-5 requires fewer sequential stages and has a smaller fixed latency contribution from weight initialization, multiplication, two-level accumulation, and activation.

\subsubsection{JJ Utilization Analysis}
Fig.~\ref{fig:performance_metrics_bl}(e) presents the estimated JJ distribution for each functional unit at different crossbar sizes.
The MAC units (accumulation and multiplication) dominate the total JJ count, with their combined share increasing from $88.79\%$ to $89.98\%$ as the crossbar size increases from $32\times32$ to $256\times256$.
Over the same range, the SNG unit maintains a relatively stable share of $9.70\%$--$9.83\%$, while the activation unit's share decreases from $1.52\%$ to $0.19\%$.

\subsubsection{Multi-Metric Analysis of Network Architecture Under Crossbar Scaling}

\begin{figure}[t!]
\centering
\includegraphics[width=1\linewidth]{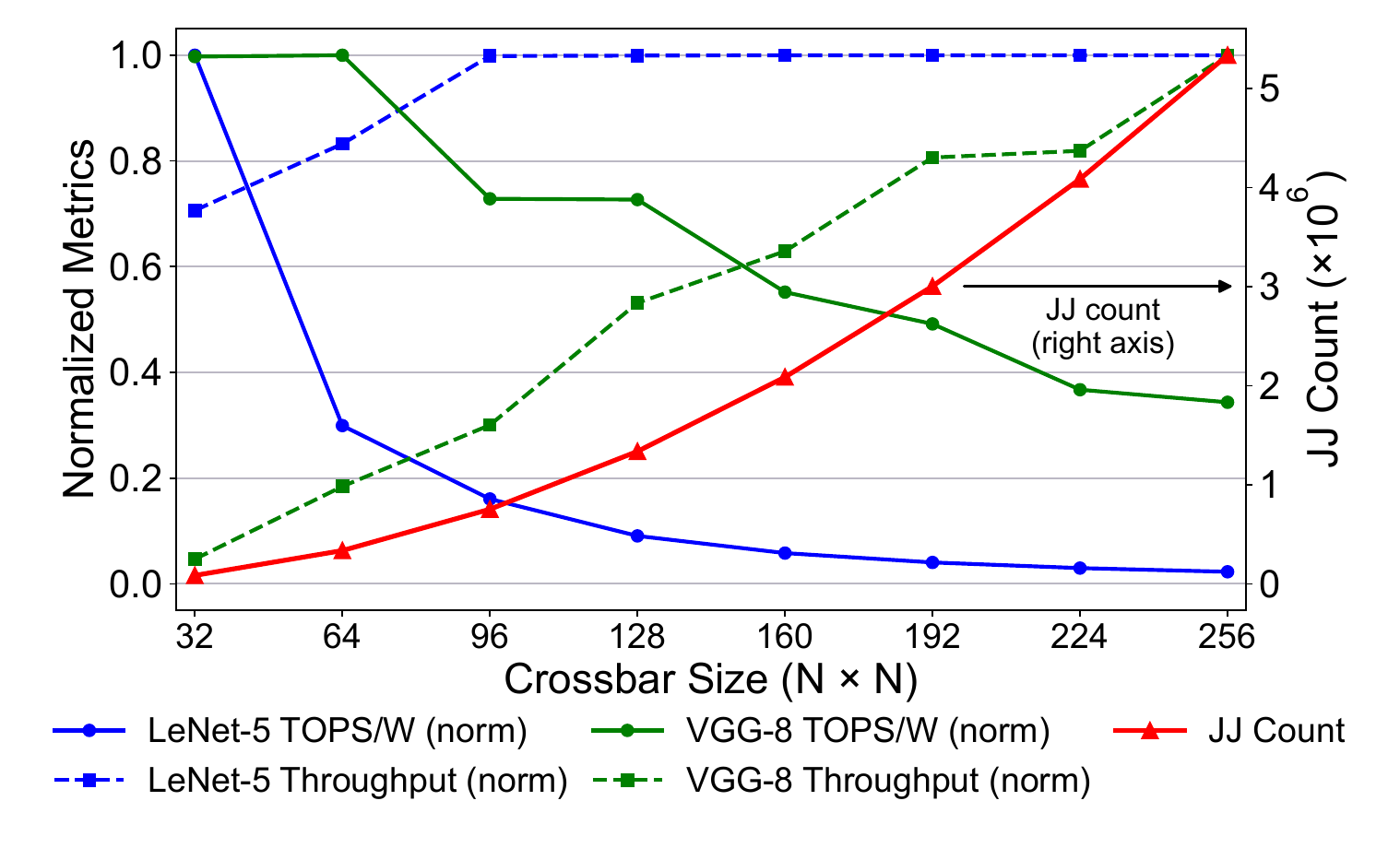}
\caption{Crossbar-size scaling of normalized TOPS/W, normalized throughput, and JJ count for LeNet-5 and VGG-8.}
\label{fig:trade_off_efficeny_throughput}
\end{figure}

As shown in Fig.~\ref{fig:trade_off_efficeny_throughput}, the simulator provides a unified evaluation of TOPS/W, throughput, and JJ cost across different crossbar scales, with the bit-stream length set to $1024$, allowing designers to compare design configurations before fabrication. TOPS/W and throughput are each normalized to their respective maximum for each network.
For the LeNet-5 model, the throughput quickly reaches saturation.
Increasing the crossbar size from $96\times96$ to $256\times256$ results in only a $0.13\%$ improvement in throughput, while TOPS/W drops by $85.8\%$.
Results show that scaling beyond $96\times96$ offers only marginal throughput benefits for LeNet-5, but substantially reduces energy efficiency.
For the larger VGG-8 model, throughput benefits significantly from scaling, reaching approximately $21.4\times$ its value at $32\times32$ as the crossbar size increases to $256\times256$, although the gains are not uniform across sizes.
At the same time, the throughput gain comes at the cost of a $65.6\%$ reduction in energy efficiency (TOPS/W).
Across the same $32\times32$ to $256\times256$ range, the total JJ count for the four-crossbar configuration increases from $8.45\times10^4$ to $5.34\times10^6$.
By enabling evaluation before fabrication, SuperSIM+ helps identify workload-dependent trade-offs among throughput, energy efficiency, and hardware cost.

\begin{table}[htbp]
\centering

\caption{Accuracy comparison of different models under various bit-stream lengths on MNIST and CIFAR-10.}
\label{tab:acc_comparison}

\resizebox{\columnwidth}{!}{%
\begin{tabular}{cccccc}
\toprule
\multicolumn{6}{c}{\textbf{MNIST}} \\
\midrule
\multicolumn{2}{c}{\textbf{LeNet-5}} & \multicolumn{2}{c}{\textbf{VGG-8}} & \multicolumn{2}{c}{\textbf{DenseNet-40}} \\
\cmidrule(r){1-2} \cmidrule(r){3-4} \cmidrule(r){5-6}
\textbf{Bit length} & \textbf{Acc. (\%)} & \textbf{Bit length} & \textbf{Acc. (\%)} & \textbf{Bit length} & \textbf{Acc. (\%)}\\
\midrule
FP32 & 98.99                & FP32  & 99.49               & FP32  & 99.60\\
FP32-RS\textsuperscript{1}    & {98.47} & FP32-RS\textsuperscript{1}    & {99.15} & FP32-RS\textsuperscript{1}    & {99.07} \\
256   & 88.26               & 256   & 87.13               & 256   & 70.17    \\
512   & 96.18               & 512   & 96.44               & 512   & 89.23    \\
1024  & 97.39               & 1024  & 98.07               & 1024  & 97.02    \\
2048  & 97.71               & 2048  & 98.52               & 2048  & 97.91    \\
4096  & \textbf{98.21}      & 4096  & \textbf{99.01}      & 4096  & \textbf{98.54} \\
\midrule
\multicolumn{6}{c}{\textbf{CIFAR-10}} \\
\midrule
\multicolumn{2}{c}{\textbf{LeNet-5}} & \multicolumn{2}{c}{\textbf{VGG-8}} & \multicolumn{2}{c}{\textbf{DenseNet-40}} \\
\cmidrule(r){1-2} \cmidrule(r){3-4} \cmidrule(r){5-6}
\textbf{Bit length} & \textbf{Acc. (\%)} & \textbf{Bit length} & \textbf{Acc. (\%)} & \textbf{Bit length} & \textbf{Acc. (\%)}\\
\midrule
FP32 & 79.18                & FP32  &92.07                & FP32 & 91.18 \\
FP32-RS\textsuperscript{1}    & {79.05} & FP32-RS\textsuperscript{1}    & {91.31} & FP32-RS\textsuperscript{1}    & {90.27} \\
256   & 69.49               & 256   & 78.62               & 256   & --\textsuperscript{2}    \\
512   & 75.34               & 512   & 87.28               & 512   & 70.33    \\
1024  & 77.96               & 1024  & 90.17               & 1024  & 87.25    \\
2048  & 78.38               & 2048  & 91.17               & 2048  & 89.01    \\
4096  & \textbf{78.73}      & 4096  & \textbf{91.19}      & 4096  & \textbf{89.34}\\
\bottomrule
\end{tabular}}
\par\smallskip\noindent\parbox{\columnwidth}{\footnotesize\raggedright
\textsuperscript{1}FP32 denotes standard full-precision training, while FP32-RS (Row-wise Sign) constrains the rows of the weight matrix to have alternating positive and negative signs.\par
\textsuperscript{2}A dash indicates that the model fails to achieve meaningful inference accuracy at that bit-stream length.\par}
\end{table}

\subsection{Performance Evaluation}
To evaluate the correctness and efficiency of SuperSIM+, we conducted an experimental comparison between the proposed noise-based modeling approach and a direct bit-level modeling approach across various bit lengths.

\subsubsection{Accuracy Preservation across Bit-Stream Lengths}
We first evaluate whether SuperSIM+ can preserve model performance and accurately capture stochastic behavior during inference.
Table~\ref{tab:acc_comparison} summarizes the classification results for multiple networks with different bit-stream lengths.

By mapping positive and negative weight rows to their respective CB paths, the proposed architecture supports bipolar MAC operations without requiring additional hardware for sign handling.
Averaged across the three networks, the accuracy drops from FP32 to FP32-RS are $0.46\%$ on MNIST and $0.60\%$ on CIFAR-10.
As the bit-stream length increases from $256$ to $4096$, the accuracy of the SCNN improves, approaching the FP32-RS baselines.
At $L=4096$, the accuracy drops relative to FP32-RS on MNIST are $0.26\%$, $0.14\%$, and $0.53\%$ for LeNet-5, VGG-8, and DenseNet-40, respectively.
On CIFAR-10, the corresponding accuracy drops are $0.32\%$, $0.12\%$, and $0.93\%$ for LeNet-5, VGG-8, and DenseNet-40, respectively.

\begin{figure}[t!]
\centering
\includegraphics[width=1\linewidth]{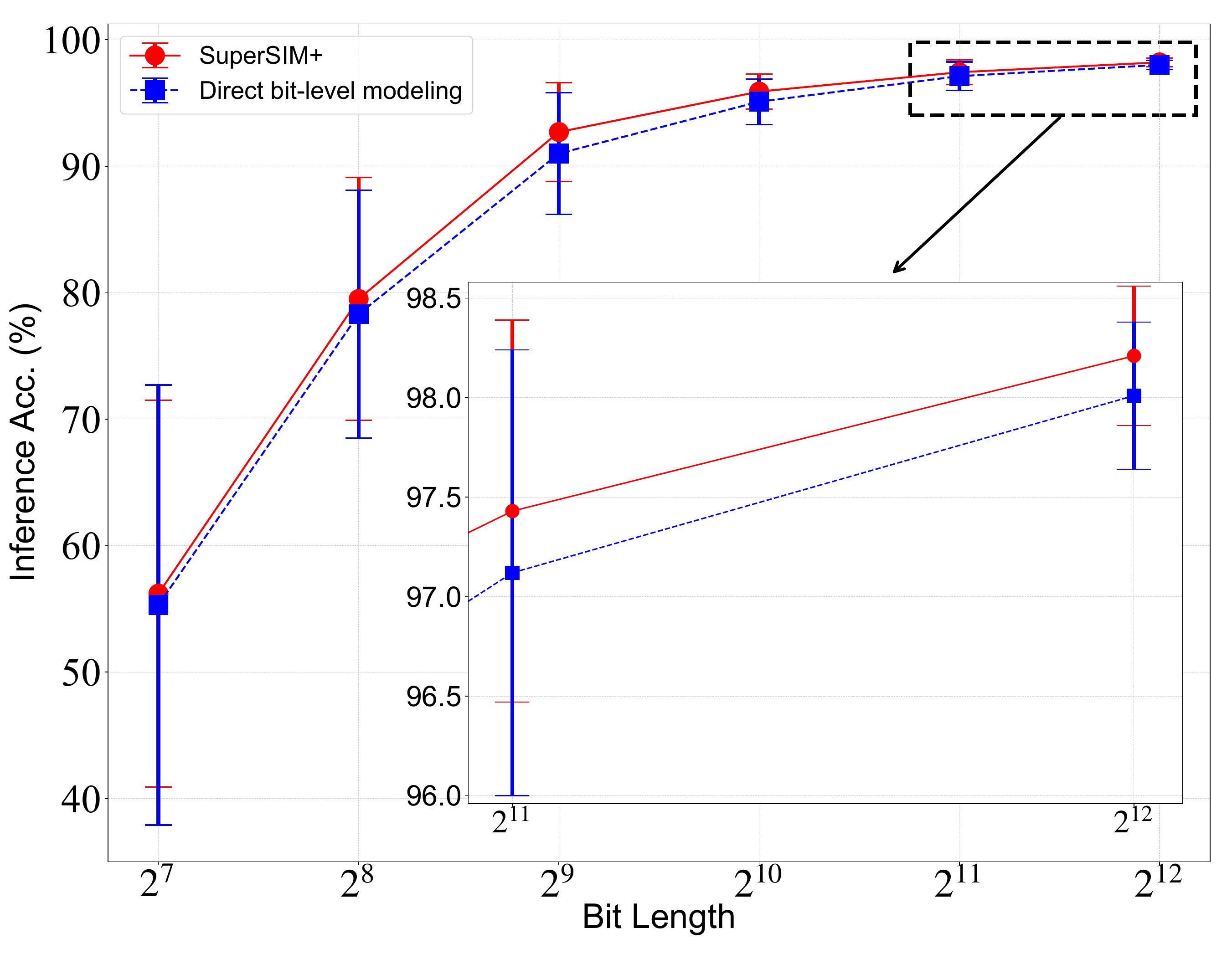}
\caption{Accuracy comparison between direct bit-level stochastic modeling and the proposed noise-based modeling method.}
\label{fig:acc_compare}
\end{figure}

We further verify the correctness of SuperSIM+ by comparing its results with direct bit-level modeling.
In the baseline setup for direct bit-level modeling, bit-streams are explicitly sampled from AQFP SNGs, where multiplications are modeled by logical AND operations and accumulation/activation are emulated using FSMs.
For each method, we performed $1{,}000$ inferences on MNIST using LeNet-5 and calculated the mean and deviation of the classification accuracy. 
As illustrated in Fig.~\ref{fig:acc_compare}, SuperSIM+ closely tracks the statistical characteristics of stochastic computing on mean and deviation behaviors. 
From $L=128$ to $L=4096$, SuperSIM+ exhibits an average accuracy discrepancy in inference of $1.8 \% $ with $0.2 \% $ in standard deviation relative to direct bit-level modeling, demonstrating its high reliability.

\subsubsection{Acceleration of the SC Simulation Process}
\begin{figure}[t!]
\centering
\includegraphics[width=1\linewidth]{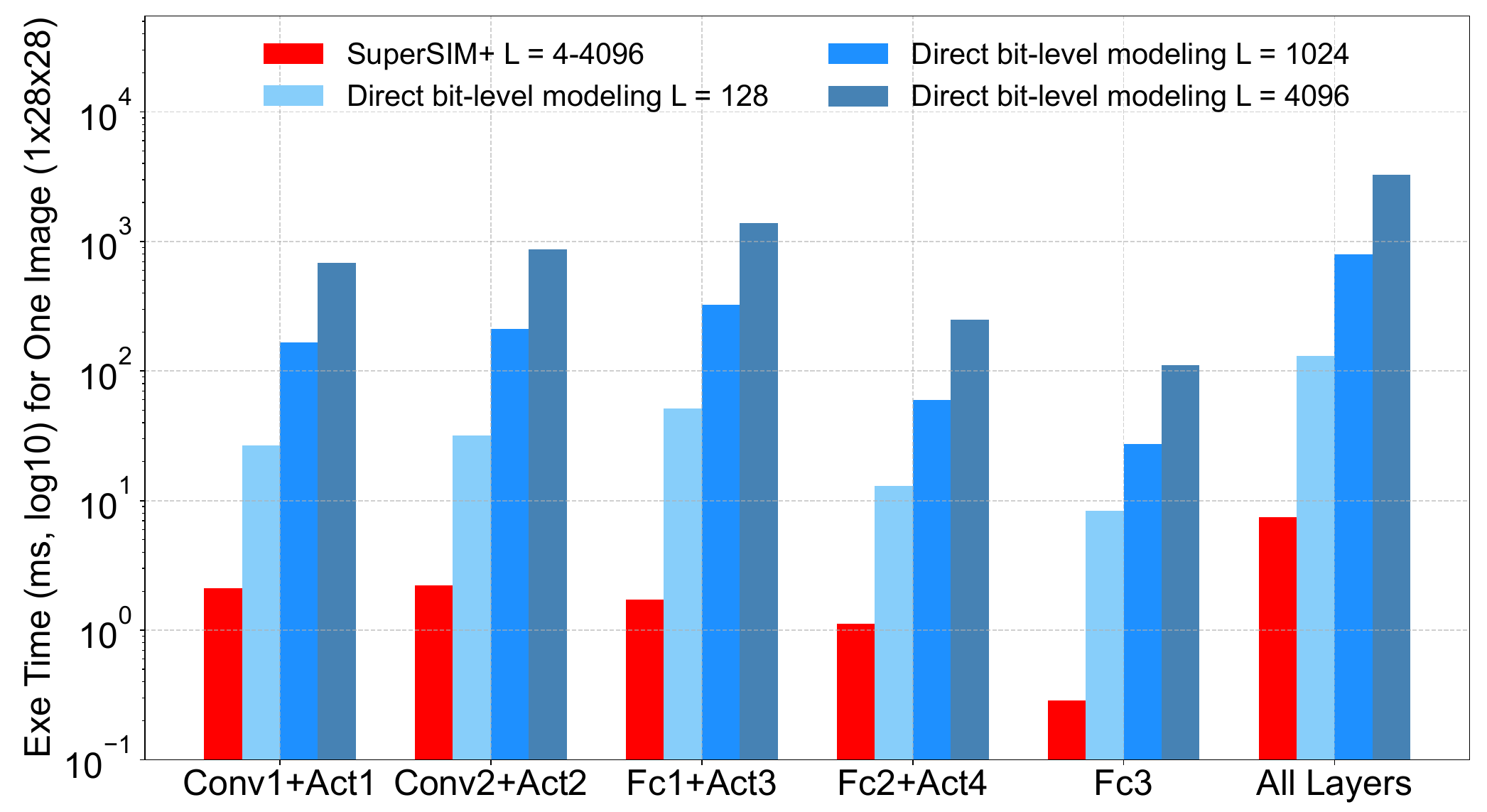}
\caption{Execution time comparison between direct bit-Level modeling and SuperSIM+.}
\label{fig:exet_compare}
\end{figure}

Fig.~\ref{fig:exet_compare} illustrates the acceleration performance of SuperSIM+, visualized as an average execution time breakdown across each layer of LeNet-5 over $1{,}000$ inference iterations with a batch size of $1$ on MNIST using an NVIDIA GeForce RTX 4060 GPU.
The runtime of direct bit-level modeling grows rapidly with increasing bit-stream length ($L=128, 1024,4096$), due to the substantial overhead of stochastic number sampling, logic MAC, and FSM-based bitwise operations.
In contrast, the proposed simulator employs a unified noise modeling strategy that eliminates redundant bit-level computations, thereby maintaining a fast and stable execution time across all bit lengths ($L=4 - 4096$).
The total execution time of the proposed simulator for end-to-end inference is merely $7.4 \pm 0.5$~ms per image, representing more than two orders of magnitude acceleration ($442\times$) over the bit-level modeling.

\section{Discussion}
As demonstrated in our evaluation, a ``one-size-fits-all'' approach is inadequate for designing superconducting stochastic-computing architectures.
Different workload characteristics, such as data shape, network depth, target accuracy, and required bit-stream length of different models, exert vastly different impacts on hardware performance.
As shown in Fig.~\ref{fig:trade_off_efficeny_throughput}, scaling up the crossbar size yields limited throughput gains for LeNet-5 beyond saturation, whereas VGG-8 benefits more substantially from larger arrays, at the cost of reduced energy efficiency.
Different networks also exhibit different latency and energy responses to bit-stream length, as shown in Fig.~\ref{fig:performance_metrics_bl}.
These results motivate workload-aware architecture design that balances throughput, energy efficiency, and accuracy.

The efficiencies reported for SuperSIM+ in Table~\ref{tab:cifar10 ppa} exclude refrigeration power. 
Assuming a refrigeration power overhead of $400$–$1000$ W/W at $4.2$ K~\cite{primavera2021considerations}, the estimated efficiency of VGG-8 at $L=1024$ decreases from $1.36\times10^3$ to $3.39$–$1.36$ TOPS/W, falling below that of the CMOS-based 8TCIM design~\cite{yu202265}. 
On a more promising note, SFQ circuits account for 99.7\% of the modeled on-chip power in the proposed architecture, suggesting that adopting energy-efficient biasing schemes such as ERSFQ or eSFQ could substantially reduce overall system energy consumption~\cite{mukhanov2011energy,ishida2020supernpu}.

\begin{figure}[t]
    \centering
    \includegraphics[width=\linewidth]{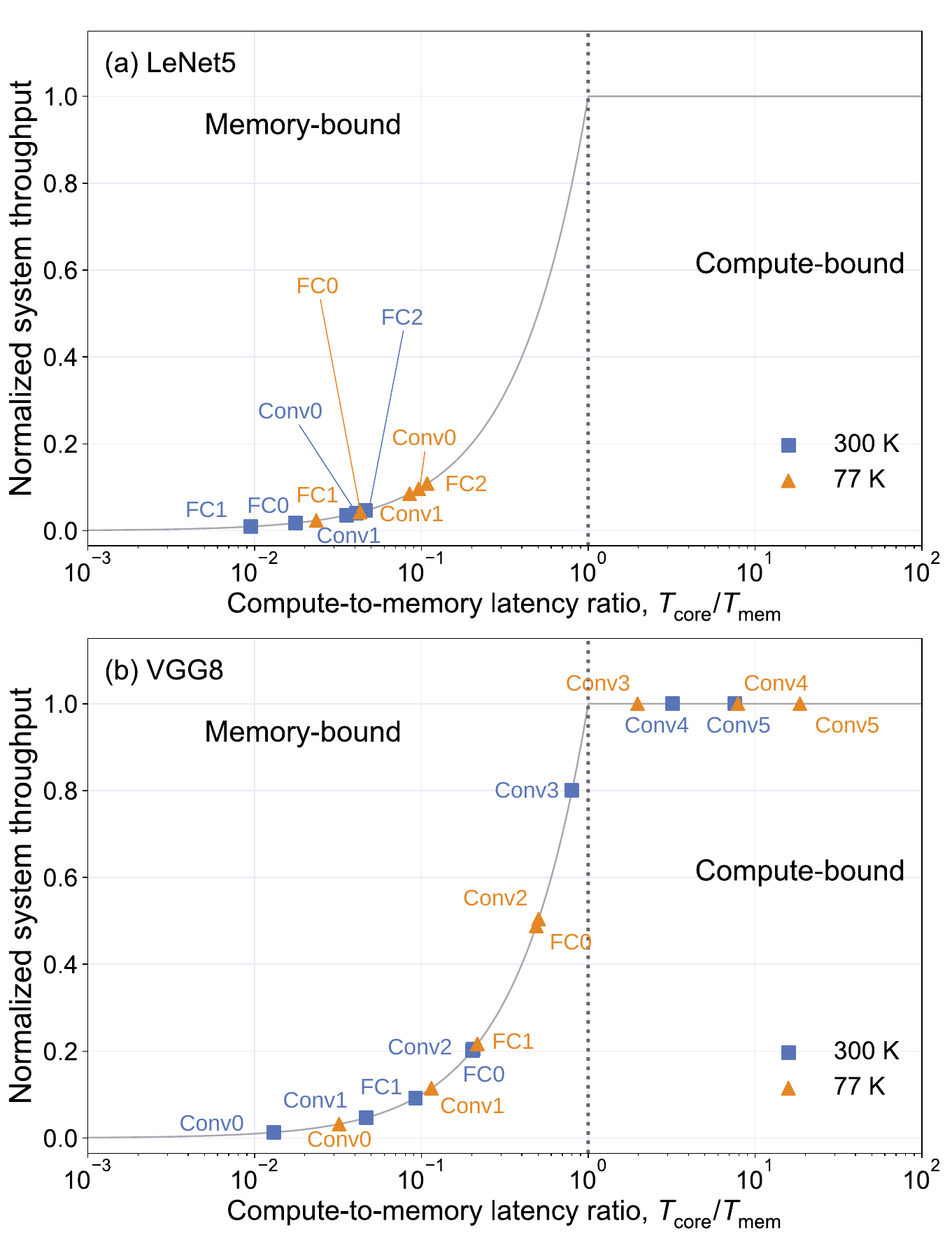}
    \caption{(a) Layer-wise memory-compute bound behavior of LeNet-5 at 300 GB/s bandwidth under 300 K and 77 K. (b) Layer-wise memory-compute bound behavior of VGG-8 at 300 GB/s bandwidth under 300 K and 77 K.}
    \label{fig:com_mem_compare}
\end{figure}

In addition, SuperSIM+ can be combined with off-chip memory modeling tools, such as CryoMEM~\cite{lee2019cryogenic,byun2022xqsim}, to enable more comprehensive system-level performance evaluation. 
We used CryoMEM to model the temperature-dependent DRAM core of a 22-nm, 8-Gb DDR4 device with 16 banks, 64-byte transactions, and a supply voltage of $V_{\mathrm{DD}}=1.2$~V at 300~K and 77~K. 
The evaluation assumes resident weights, 8-bit input and output transfers, ideal double buffering to overlap computation with memory accesses, and an effective memory bandwidth of 300 GB/s.
By comparing the computation latency and DRAM service latency of each layer, the designer can identify whether a workload is compute-bound or memory-bound. 
As shown in Fig.~\ref{fig:com_mem_compare}, we define the layer-wise compute-to-memory latency ratio for layer \(i\) as \(R_i=T_{\mathrm{core}, i}/T_{\mathrm{mem}, i}\), where \(T_{\mathrm{mem}, i}\) is the modeled DRAM service latency to read and write network data modeled by CryoMEM, and \(T_{\mathrm{core}, i}\) is the computational latency estimated by SuperSIM+. 
\(R_i>1\) indicates a compute-bound layer; \(R_i<1\) indicates a memory-bound layer.
The co-simulation results enable designers to apply bottleneck-specific optimization strategies.
For memory-bound layers, designers should focus on reducing off-chip traffic through tiling, data reuse, and lower-precision representations, whereas optimization of compute-bound layers should prioritize increased computational parallelism. 
When the compute array is underutilized, right-sizing the array can further improve energy efficiency without sacrificing throughput.

More broadly, we believe that workload-aware design is not only essential for superconducting SCNN accelerators, but is also generally important for other accelerator architectures.
Rather than following a fixed scaling rule, architecture design should be tailored to the characteristics of the target workload to achieve favorable system-level performance.

\section{Conclusion}
This work presents SuperSIM+, which combines accuracy analysis with power, performance, and JJ estimation to support PIM design space exploration for SCNNs implemented in superconducting Josephson-junction circuits.
SuperSIM+ incorporates noise injection derived from circuit-level measurements and SPICE simulations, enabling hardware-calibrated modeling of stochastic quantization, MAC operation, and FSM-based activation for SCNN. 
Following user customization of architectural configurations such as neural network topology, model parameters, stochastic quantization bit width, and crossbar array size, the simulator efficiently produces a detailed analysis of network behavior and hardware performance.
These include inference accuracy, module-level energy consumption, latency, and Josephson junction distribution.
The proposed simulator enables users to quickly assess the point at which additional hardware resources no longer translate into proportional performance gains and facilitates design space exploration and parameter impact analysis.
In future work, we intend to enhance the comprehensiveness of the simulation by integrating more circuit-level hardware characteristics, such as interconnect routing effects and the read/write dynamics of crossbar arrays, and extend the simulator to cover more architecture templates and algorithm mapping strategies.

\section*{Acknowledgments}
This work was supported by the JST FOREST Program (Grant Number JPMJFR226W) and JSPS KAKENHI (Grant Numbers JP22H03365, JP23K03365, and JP22H00220).

We used OpenAI ChatGPT and Google Gemini only for grammar correction and language polishing. 
These tools did not generate research ideas, technical content, results, figures, or references. 

Nobuyuki Yoshikawa, a coauthor of this manuscript, serves as an Associate Editor of \emph{IEEE Transactions on Applied Superconductivity}.

\bibliographystyle{IEEEtran}
\bibliography{bib/mybib}

\vfill

\end{document}